\documentclass[12pt]{article}
\usepackage{amsmath}
\usepackage{graphicx,psfrag}
\graphicspath{{./}}
\usepackage{subfig}
\usepackage{enumerate}
\usepackage{natbib}
\usepackage{authblk}

\usepackage{amssymb}
\usepackage[colorlinks,citecolor=blue,urlcolor=blue]{hyperref}
\usepackage{mathrsfs}
\usepackage{amsfonts,anysize,amsmath,indentfirst,geometry}
\usepackage{bm}
\usepackage{amsthm}
\usepackage{multirow}
\usepackage{chngpage}
\usepackage{array}
\usepackage{rotating}
\usepackage{setspace}
\usepackage{graphicx}
\usepackage{epsfig}
\usepackage{amsbsy}
\usepackage{booktabs}
\usepackage[table]{xcolor}
\usepackage{placeins}

\usepackage{array}
\usepackage{booktabs}
\usepackage{graphicx}

\newtheorem{remark}{\underline{\bf Remark}}

\newtheorem{thm}{Theorem}

\def\T{{\mathrm{\scriptscriptstyle T}}}

\def\boxit#1{\vbox{\hrule\hbox{\vrule\kern6pt\vbox{\kern6pt#1\kern6pt}\kern6pt\vrule}\hrule}}
\def\bqe{\begin{eqnarray}}
\def\eqe{\end{eqnarray}}

\newcommand{\blind}{0}

\IfFileExists{algorithm.sty}{\usepackage{algorithm}}{\usepackage{float}\newfloat{algorithm}{htbp}{loa}\floatname{algorithm}{Algorithm}}
\IfFileExists{algorithmic.sty}{\usepackage{algorithmic}\let\BuiltinAlgorithmic\relax}{}
\ifdefined\BuiltinAlgorithmic\else
\newcounter{ALGline}\newcount\ALGdepth
\newenvironment{algorithmic}[1][]{\setcounter{ALGline}{0}\ALGdepth=0\begin{list}{\scriptsize\arabic{ALGline}:}{\usecounter{ALGline}\setlength{\leftmargin}{1.5em}\setlength{\labelwidth}{1.2em}\setlength{\itemsep}{2pt}\setlength{\parsep}{0pt}}}{\end{list}}
\newcommand{\STATE}{\item\hspace*{\the\ALGdepth em}}
\newcommand{\FOR}[1]{\STATE\textbf{for} #1 \textbf{do}\advance\ALGdepth by1}
\newcommand{\ENDFOR}{\advance\ALGdepth by-1\STATE\textbf{end for}}
\newcommand{\IF}[1]{\STATE\textbf{if} #1 \textbf{then}\advance\ALGdepth by1}
\newcommand{\ENDIF}{\advance\ALGdepth by-1\STATE\textbf{end if}}
\newcommand{\ELSE}{\advance\ALGdepth by-1\STATE\textbf{else}\advance\ALGdepth by1}
\newcommand{\WHILE}[1]{\STATE\textbf{while} #1 \textbf{do}\advance\ALGdepth by1}
\newcommand{\ENDWHILE}{\advance\ALGdepth by-1\STATE\textbf{end while}}
\fi

\begin{document}
\doublespacing

\def\spacingset#1{\renewcommand{\baselinestretch}%
{#1}\small\normalsize} \spacingset{1}

  \title{\bf Empirical Likelihood Inference for Distributed Sparse Expectile Regression via Poisson Subsampling}

\if0\blind
{

\author[1]{Chaohui Guo}
  \author[2]{Tingting Li\thanks{Corresponding author. E-mail address: tinalee@swu.edu.cn}}
  \affil[1]{School of Mathematical Sciences, Chongqing Normal University, China}
  \affil[2]{School of Mathematics and Statistics, Southwest University, China}

} \fi
  \maketitle

\bigskip

\begin{abstract}

We propose an empirical likelihood (EL) method for inference on selected coefficients in distributed high-dimensional expectile regression. For each candidate model size, we retain the predictors most frequently selected across workers and refit the resulting model using the full data. A high-dimensional Bayesian information criterion determines the final model. We use the selected fit to design a Poisson subsample for inference. The sampling design accounts for unequal worker sample sizes and minimizes the total conditional variance of a one-step approximation to the weighted coefficient estimator, subject to the expected subsample size and bounds on inclusion probabilities.
Under the stated conditions, the selection procedure consistently recovers the active set. With a fixed number of active predictors, we establish asymptotic normality of the inverse probability weighted estimator and chi-square limits for the full and profile EL statistics. To avoid a separate constrained model fit for each candidate parameter value, we construct pseudo-observations from a single fit to the observed subsample and form the projected EL statistic by constraining their weighted mean to the candidate value. The same bootstrap refits calibrate signed-root intervals for individual coefficients and joint confidence regions for prespecified groups of coefficients. The coverage probabilities of both the marginal intervals and the joint regions converge to the nominal level. We evaluate the method in simulations and apply it to superconductivity data to examine how associations between elemental composition and critical temperature vary across expectile levels and to prioritize candidate materials for screening.

\end{abstract}


\section{Introduction}\label{sec:intro}

This study is motivated by a superconductivity dataset containing
21263 records. The response is the log critical temperature,
$\log(T_c)$, and the predictors summarize each material's elemental
composition and properties. Critical temperatures vary widely even
among materials with the same number of constituent elements. To
describe this variation, we compare lower, central, and upper
empirical expectiles of $\log(T_c)$ across groups defined by element
count and across deciles of mean atomic mass. These comparisons
motivate us to ask which elemental descriptors are associated with
the conditional expectiles of $\log(T_c)$ after accounting for the
other predictors and how those associations vary across expectile
levels. We quantify uncertainty in the selected coefficients using
confidence intervals and assess the predictive accuracy of each model on
the test sets from repeated random training--test splits.

Expectile regression estimates conditional expectiles by weighting
squared residuals according to their signs \citep{newey1987}.
At $\tau=0.5$, the weights are equal and the conditional expectile
coincides with the conditional mean. For $\tau>0.5$, the loss gives
greater weight to observations whose measured $\log(T_c)$ lies above
the fitted value, while for $\tau<0.5$ it gives greater weight to
those below it. Comparing fits across levels therefore allows us to
examine whether an elemental descriptor is more strongly associated
with the upper or lower conditional expectiles of $\log(T_c)$ than
with its conditional mean.
We study these associations in sparse high-dimensional expectile
regression with data distributed across multiple machines. At each
expectile level, the regression coefficients are common across
machines, while sample sizes and the distributions of covariates
and errors may differ. We use the full distributed data to identify
the common active set and a Poisson subsample to construct confidence
sets for the corresponding coefficients.

Existing approaches to
high-dimensional variable selection include marginal screening,
which ranks predictors by their individual associations with the
response, and iterative screening, which reassesses predictors
after accounting for those already selected
\citep{ChengHondaLiPeng2014,LiZhengPengHuang2016,YueLi2017,YangZhuGeorge2021,LiangYang2026}.
Adaptive penalties accommodate correlated predictors
\citep{YangYang2021AMM,XiaYangYang2022}, structured penalties
exploit groups of predictors \citep{TanYang2024Group}, and
selection consistency has been established for lasso-type procedures
\citep{YangYang2018,YangYang2021CSTM}. Subset selection is
particularly useful here because it allows machines to compare
models at a common candidate size. Primal--dual updates, support
detection followed by restricted fitting, and variable exchanges
make subset searches computationally feasible
\citep{JiaoJinLu2015,HuangJiaoLiuLu2018,MingYang2025SDAR,WenEtAl2020BeSS,ZhuEtAl2020ABESS}.
Recent work extends subset selection to distributed regression and
sparse multiplicative regression
\citep{MingYang2025Distributed,MingYangXia2025}. In our setting,
however, local expectile fits can select different predictors even
when the population coefficients are common. The challenge is to
reconcile these local selections and determine a model size that
the distributed data support. For each candidate size $s$, each
machine minimizes the local expectile loss subject to an $\ell_0$
constraint. We retain the $s$ predictors selected most frequently
across machines, refit the resulting model using all observations,
and compare the refitted models with a high-dimensional Bayesian
information criterion. Under the stated conditions, this procedure
recovers both the true model size and the true active set with
probability tending to one.

Once a common model has been selected across workers, the next
question is how to choose a subsample for inference on its
coefficients. \citet{YuEtAl2022} derived optimal Poisson inclusion
probabilities for distributed quasi-likelihood estimation, and
\citet{LiXiaZhang2024Multiplicative} combined Poisson subsampling
with regularized variable selection in distributed multiplicative
regression. For expectile regression, \citet{LiXiaZhang2024Expectile}
studied Poisson subsampling with a growing number of coefficients,
and \citet{LiZhang2025} combined a surrogate loss with Poisson
subsampling for estimation from unevenly distributed data. In our
setting, the estimating equation gives equal weight to each worker's
mean score. An observation on worker $r$ therefore contributes in
proportion to $1/N_r$. Even observations with identical residuals
and covariates can have different influences on the coefficient
estimates if their workers have different sample sizes. This
difference must be reflected in the subsampling probabilities.

A further question is how to quantify uncertainty when the same
full dataset determines both the selected model and the inclusion
probabilities. Conditional on the full data, the Poisson inclusion
indicators are independent, and inverse-probability weighting makes
the subsample score unbiased for the full-data score. To establish
coverage for the true active coefficients across repeated datasets
and subsamples, we must also account for variable selection.
Empirical likelihood (EL) provides a framework for inference based
on estimating equations \citep{QinLawless1994}.
\citet{HjortMcKeagueVanKeilegom2009} extended this framework to
estimating equations with plug-in quantities and studied bootstrap
calibration. Subsequent work incorporated variable selection through
penalized EL \citep{FuHuLi2024} and adapted EL to large datasets
through sample splitting, distributed computation, and grouping
\citep{JaegerLazar2020,MaWangZhou2022,ChenLiuYang2026,WangXiong2025}.
Under two-step Poisson sampling, \citet{FanEtAl2026ELW} used EL
weights to incorporate auxiliary information. EL inference for
selected coefficients remains less studied when the data are both
distributed and high-dimensional and the selected model guides
subsampling. We address this setting by using all workers' data
to identify active predictors and a smaller Poisson subsample to
construct confidence sets for their coefficients.

Our contributions are threefold. First, for each candidate model
size, we retain the predictors most frequently selected across
workers and refit the resulting model using data from all workers.
A high-dimensional Bayesian information criterion then selects the
model size. Under the stated conditions, the procedure recovers
the true model size and active set with probability tending to one.
This consistency result links inference on the selected model to
inference on the true active coefficients.
Second, we choose the inclusion probabilities to control the
variability of the coefficient estimates. We linearize the weighted
estimating equation around the full-data fit on the selected model
and use its inverse curvature to express each observation's
first-order contribution to the coefficient vector. The resulting
probabilities account for the fitted residual, the selected
covariates, and the worker sample size. Conditional on the full
data, the allocation minimizes the sum of the variances of the
one-step coefficient estimates among Poisson designs with the same
expected subsample size and bounds on inclusion probabilities.
Third, for a fixed number of active predictors, we establish
asymptotic normality of the inverse-probability-weighted expectile
estimator and chi-square limits for the full and profile EL
statistics based on worker-level scores. Evaluating the profile
statistic can require a separate constrained fit for each candidate
parameter value. We therefore develop a projected EL procedure
that uses observation-level weighted scores from a single fit to
the observed subsample to evaluate all candidate values. The same
bootstrap refits calibrate signed-root confidence intervals for
prespecified active coefficients and joint confidence regions for
prespecified linear contrasts. Both attain nominal coverage
asymptotically.

Sections~\ref{subsec:selection}, \ref{subsec:subsampling}, and
\ref{sec:el} develop the distributed variable selection procedure,
the Poisson subsampling design, and empirical likelihood (EL)
inference for the selected coefficients, respectively.
Section~\ref{sec:simulation} assesses variable selection and
coefficient estimation and compares EL, bootstrap, and Wald
methods in terms of marginal and joint coverage and marginal
interval length. Section~\ref{sec:superconductivity-application}
uses superconductivity data to illustrate inference on the selected
coefficients, evaluate out-of-sample prediction across repeated
training--test splits, and compare screening rules for identifying
Cu--O records with critical temperatures of at least 77~K.
Section~\ref{sec:conclusion} concludes the paper.
The Supplementary Material contains the proofs.

\section{Distributed expectile regression via an \texorpdfstring{$\ell_0$}{l0} constraint}
\label{subsec:selection}

We partition the full dataset of $N$ observations across $R$ workers.
Worker $r$ stores
$\mathcal D_r=\{(\bm X_{ri},Y_{ri})\}_{i=1}^{N_r}$, where
$N=\sum_{r=1}^R N_r$. At a prescribed expectile level
$\tau\in(0,1)$, we consider the conditional expectile model
\begin{equation}\label{model}
Y_{ri}=\bm X_{ri}^{\T}\bm\beta^*+\epsilon_{ri},
\end{equation}
where $\bm X_{ri}\in\mathbb R^{p}$, $\bm\beta^*\in\mathbb R^{p}$
is common to all machines, and
$\mathbb E\{\phi_\tau(\epsilon_{ri})\mid\bm X_{ri}\}=0$.
The asymmetric squared loss and its derivative are
$\ell_\tau(u)=u^2|\tau-\mathbb I(u\leq0)|$ and
$\phi_\tau(u)=2u|\tau-\mathbb I(u\leq0)|$, respectively.
The loss is continuously differentiable with a Lipschitz derivative,
although its second derivative need not exist at zero.
For $u\neq0$, let $\psi_\tau(u)=2|\tau-\mathbb I(u\leq0)|$.
At zero, we set $\psi_\tau(0)=2(1-\tau)$ when evaluating the
working curvature.

Let $\mathcal J=\{1,\ldots,p\}$ denote the set of predictor indices.
For any $\mathcal A\subseteq\mathcal J$, let $|\mathcal A|$ denote
its cardinality and $\mathcal A^c=\mathcal J\setminus\mathcal A$
its complement. Write $\bm\beta_{\mathcal A}$ and
$\bm X_{ri,\mathcal A}$ for the subvectors of $\bm\beta$ and
$\bm X_{ri}$ indexed by $\mathcal A$, respectively. The true active
set is $\mathcal A^*=\{j\in\mathcal J:\beta_j^*\ne 0\}$, the inactive
set is $\mathcal I^*=\mathcal J\setminus\mathcal A^*$, and
$s^*=|\mathcal A^*|$ is the number of active predictors. Write
$\|\bm\beta\|_0=\sum_{j=1}^p\mathbb I(\beta_j\ne0)$.
For a prescribed model size $s$, the full-data subset selection
problem is
\begin{equation}\label{eq3-full}
\min_{\bm\beta:\,\|\bm\beta\|_0\leq s}
\mathcal L_N(\bm\beta),
\end{equation}
where
$\mathcal L_N(\bm\beta)
=\sum_{r=1}^R\sum_{i=1}^{N_r}
\ell_\tau(Y_{ri}-\bm X_{ri}^{\T}\bm\beta)$.

To construct a candidate model of size $s$ for the full-data problem,
we begin with local subset selection. On worker $r$, the local expectile loss is
$\mathcal L_{N_r}(\bm\beta)
=\sum_{i=1}^{N_r}
\ell_\tau\!\left(Y_{ri}-\bm X_{ri}^{\T}\bm\beta\right)$.
For the same model size $s$, we approximately solve the local subset
selection problem
\[
\min_{\bm\beta\in\mathbb R^p}\mathcal L_{N_r}(\bm\beta)
\quad\text{subject to}\quad \|\bm\beta\|_0\le s.
\]
Following \citet{WenEtAl2020BeSS}, we update the local support by
ranking predictors using a coordinatewise quadratic approximation to
the local expectile loss.
At the current coefficient vector $\bm\beta^\diamondsuit$, write
$\epsilon_{ri}^\diamondsuit
=Y_{ri}-\bm X_{ri}^{\T}\bm\beta^\diamondsuit$ for the residual.
The gradient and coordinatewise working curvatures are
$
\bm g^\diamondsuit
=
\nabla\mathcal L_{N_r}(\bm\beta^\diamondsuit)
=
-\sum_{i=1}^{N_r}
\phi_\tau(\epsilon_{ri}^\diamondsuit)\bm X_{ri},
h_j^\diamondsuit
=
\sum_{i=1}^{N_r}
\psi_\tau(\epsilon_{ri}^\diamondsuit)X_{rij}^2$ for
$j\in\mathcal J$, where $X_{rij}$ is the $j$th component of $\bm X_{ri}$.
 For each $j\in\mathcal J$, let $g_j^\diamondsuit$
be the $j$th component of $\bm g^\diamondsuit$ and define
$
d_j^\diamondsuit=-\frac{g_j^\diamondsuit}{h_j^\diamondsuit},
\Delta_j^\diamondsuit
=\sqrt{h_j^\diamondsuit}
 \bigl(\beta_j^\diamondsuit+d_j^\diamondsuit\bigr).
$
Holding the other coefficients fixed, setting the $j$th coefficient
to zero raises the approximate loss by $(\Delta_j^\diamondsuit)^2/2$
above its coordinatewise minimum. Each update retains the $s$
predictors with the largest $|\Delta_j^\diamondsuit|$. For a fixed model size $s$,
Algorithm~\ref{alg:bss} alternates restricted expectile fitting with
these support updates to obtain the local active set
$\hat{\mathcal A}_r(s)$ on worker $r$.

\begin{algorithm}[]
\caption{Expectile-based subset selection for a given model size $s$ ({\sf ESSA})}
\label{alg:bss}
\begin{algorithmic}[1]

\STATE \textbf{Input:} Local data $\mathcal D_r$, expectile level
$\tau\in(0,1)$, model size $s$, and maximum number $J\geq1$ of restricted fits.

\STATE Set $\bm\beta^0=\bm 0$. For each $j\in\mathcal J$, compute
$
g_j^0=-\sum_{i=1}^{N_r}\phi_\tau(Y_{ri})X_{rij},
h_j^0=\sum_{i=1}^{N_r}\psi_\tau(Y_{ri})X_{rij}^2,
\Delta_j^0=-{h_j^0}^{-1/2}{g_j^0}.$
Let $\mathcal A^0$ be the set of indices corresponding to the
$s$ largest values of $|\Delta_j^0|$, and set
$\mathcal I^0=\mathcal J\setminus\mathcal A^0$.

\FOR{$m=0,\ldots,J-1$}

\STATE Set $\bm\beta_{\mathcal I^m}^{m+1}=\bm 0$ and refit the
expectile model on $\mathcal A^m$ by solving
$
\bm\beta_{\mathcal A^m}^{m+1}
=\arg\min_{\bm b\in\mathbb R^s}
\sum_{i=1}^{N_r}
\ell_\tau\!\left(Y_{ri}-\bm X_{ri,\mathcal A^m}^{\T}\bm b\right).
$
\STATE Compute the residuals
$\hat\epsilon_{ri}^{m+1}
=Y_{ri}-\bm X_{ri}^{\T}\bm\beta^{m+1}$
for $i=1,\ldots,N_r$. For each $j\in\mathcal J$, compute
$
g_j^{m+1}
=-\sum_{i=1}^{N_r}
  \phi_\tau(\hat\epsilon_{ri}^{m+1})X_{rij},
h_j^{m+1}
=\sum_{i=1}^{N_r}
  \psi_\tau(\hat\epsilon_{ri}^{m+1})X_{rij}^2,
d_j^{m+1}
=-\frac{g_j^{m+1}}{h_j^{m+1}},
\Delta_j^{m+1}
=\sqrt{h_j^{m+1}}\bigl(\beta_j^{m+1}+d_j^{m+1}\bigr).
$
\STATE Let $\mathcal A^{m+1}$ be the set of indices corresponding
to the $s$ largest values of $|\Delta_j^{m+1}|$, and set
$\mathcal I^{m+1}=\mathcal J\setminus\mathcal A^{m+1}$.

\IF{$\mathcal A^{m+1}=\mathcal A^m$ or $m=J-1$}
\STATE Set $\hat{\mathcal A}_r(s)=\mathcal A^m$,
$\hat{\mathcal I}_r(s)=\mathcal I^m$, and
$\hat{\bm\beta}_r(s)=\bm\beta^{m+1}$, and stop.
\ENDIF

\ENDFOR

\STATE \textbf{Output:} $\hat{\mathcal A}_r(s)$, $\hat{\mathcal I}_r(s)$ and
$\hat{\bm\beta}_r(s)$.

\end{algorithmic}
\end{algorithm}

\begin{figure}[H]
\centering
\includegraphics[width=0.85\textwidth]{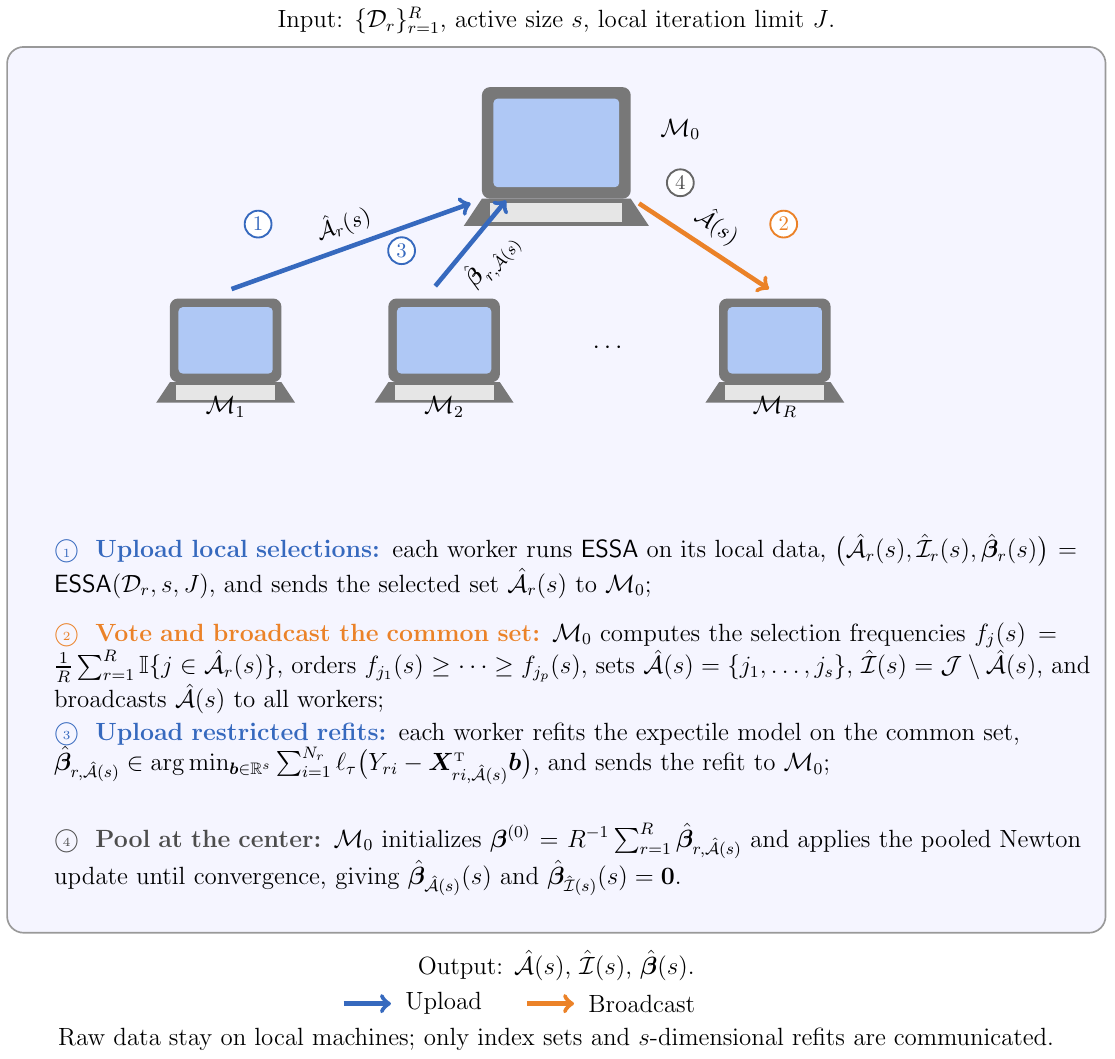}
\caption{Communication workflow for distributed subset selection
and pooled expectile refitting.}
\label{fig:dessa}
\end{figure}

Figure~\ref{fig:dessa} shows how the local active sets
$\hat{\mathcal A}_r(s)$ are combined to produce a single model.
The workers run Algorithm~\ref{alg:bss} in parallel and send their
selected indices to the central machine. The central machine retains
the $s$ predictors selected most often and broadcasts the resulting
common active set $\hat{\mathcal A}(s)$. Each worker then refits the
model on this set and sends its coefficient estimate to the central
machine, which averages the estimates to initialize the pooled
Newton iteration. During that iteration, the central
machine broadcasts the current coefficients, and the workers return
their gradients and working curvature matrices on the common active
set. The raw data remain on the workers.

For the prescribed model size $s$, Algorithm~\ref{alg:1} implements
this workflow as a distributed expectile-based subset selection
procedure ({\sf DESSA}). The common active set
$\hat{\mathcal A}(s)$ determines which coefficients are estimated.
The pooled refit then uses observations from all workers to estimate
those coefficients and returns the full vector $\hat{\bm\beta}(s)$
with zeros outside the common active set.

\begin{algorithm}[H]

\caption{Distributed expectile-based subset selection algorithm
for a given active size $s$ ({\sf DESSA}).}
\label{alg:1}
\begin{algorithmic}[1]

\STATE \textbf{Input:} Distributed data
$\{\mathcal D_r\}_{r=1}^R$, expectile level $\tau$,
active size $s$, and maximum number $J$ of local restricted fits.

\FOR{$r=1,\ldots,R$ in parallel}

\STATE Compute $
\bigl(
\hat{\mathcal A}_r(s),
\hat{\mathcal I}_r(s),
\hat{\bm\beta}_r(s)
\bigr)
=
\text{Algorithm~\ref{alg:bss}}
\bigl(\mathcal D_r,\tau,s,J\bigr).
$

\ENDFOR
\STATE Transmit the active sets
$\{\hat{\mathcal A}_r(s)\}_{r=1}^R$
from all workers to the central machine.

\STATE  At the central machine, compute the selection frequency
of each variable across all workers:
$
f_j(s)
=
\frac1R\sum_{r=1}^R
\mathbb I\{j\in\hat{\mathcal A}_r(s)\},
\quad j\in\mathcal J.
$

\STATE  Denote the resulting order by $j_1,\ldots,j_p$, so that
$f_{j_1}(s)\geq\cdots\geq f_{j_p}(s)$, and set
$
\hat{\mathcal A}(s)=\{j_1,\ldots,j_s\},
\hat{\mathcal I}(s)=\mathcal J\setminus\hat{\mathcal A}(s).
$

\STATE Broadcast $\hat{\mathcal A}(s)$
to all workers for restricted expectile refitting.

\FOR{$r=1,\ldots,R$ in parallel}
    \STATE Fit the local expectile model on the common set
    $\hat{\mathcal A}(s)$ by computing
$
    \hat{\bm\beta}_{r,\hat{\mathcal A}(s)}
   = \arg\min_{\bm b\in\mathbb R^s}
    \sum_{i=1}^{N_r}
    \ell_\tau\!\left(
    Y_{ri}-\bm X_{ri,\hat{\mathcal A}(s)}^{\T}\bm b
    \right).
 $
    Send $\hat{\bm\beta}_{r,\hat{\mathcal A}(s)}$ to the central machine.
\ENDFOR

\STATE At the central machine, initialize
$\bm\beta^{(0)}=R^{-1}\sum_{r=1}^R
\hat{\bm\beta}_{r,\hat{\mathcal A}(s)}$.

\STATE Starting at $t=0$, stop if
$\left\|\sum_{r=1}^R (N_r/N)\bm g_r^{(t)}\right\|_\infty
\leq 10^{-8}$, where $\bm g_r^{(t)}$ is defined in Remark~\ref{rem:pooled-newton}. Otherwise, apply the pooled Newton update
\eqref{eq:pooled-newton-full} and proceed to the next iteration. At termination, set
$\hat{\bm\beta}_{\hat{\mathcal A}(s)}(s)=\bm\beta^{(t)}$
and $\hat{\bm\beta}_{\hat{\mathcal I}(s)}(s)=\bm 0$.

\STATE \textbf{Output:} $\hat{\mathcal A}(s)$,
$\hat{\mathcal I}(s)$, and $\hat{\bm\beta}(s)$.

\end{algorithmic}
\end{algorithm}

\begin{remark}\label{rem:pooled-newton}
For a given model size $s$, let $\mathcal A=\hat{\mathcal A}(s)$.
The central machine starts the pooled Newton iteration at the
arithmetic mean of the local fits on this common active set,
$\bm\beta^{(0)}=R^{-1}\sum_{r=1}^R\hat{\bm\beta}_{r,\mathcal A}$.
At iteration $t$, the central machine broadcasts the current
coefficient vector. Worker $r$ computes the residuals
$u_{ri}^{(t)}=Y_{ri}-\bm X_{ri,\mathcal A}^{\T}\bm\beta^{(t)}$
and sends its local mean gradient and working curvature matrix to
the central machine,
$
\bm g_r^{(t)}
=-\frac{1}{N_r}\sum_{i=1}^{N_r}
  \phi_\tau(u_{ri}^{(t)})\bm X_{ri,\mathcal A},
\bm H_r^{(t)}
=\frac{1}{N_r}\sum_{i=1}^{N_r}
  \psi_\tau(u_{ri}^{(t)})\bm X_{ri,\mathcal A}
  \bm X_{ri,\mathcal A}^{\T}.
$
The pooled refit minimizes the mean expectile loss over all $N=\sum_{r=1}^R N_r$ observations. To recover the gradient and working curvature of this
mean loss, the central machine weights each worker's contribution
by $N_r/N$. At iteration $t$, it stops if the pooled gradient
satisfies
$
\left\|\sum_{r=1}^R \frac{N_r}{N}\bm g_r^{(t)}\right\|_\infty
\leq 10^{-8}.
$
In this case, it sets $\hat{\bm\beta}_{\mathcal A}(s)=\bm\beta^{(t)}$
and sets all coefficients outside $\mathcal A$ to zero.
Otherwise, it computes the full Newton update
\begin{equation}\label{eq:pooled-newton-full}
{\bm\beta}^{(t+1)}
=\bm\beta^{(t)}
-\left(\sum_{r=1}^R\frac{N_r}{N}\bm H_r^{(t)}\right)^{-1}
 \left(\sum_{r=1}^R\frac{N_r}{N}\bm g_r^{(t)}\right).
\end{equation}

\end{remark}

Algorithm~\ref{alg:1} constructs a candidate model for a prescribed
active-set size $s$. To choose the size from the data, we apply the
algorithm for $s=1,\ldots,s_{\max}$ and compare the pooled fits using
the high-dimensional Bayesian information criterion
\begin{equation}\label{eq11C-full}
\operatorname{HBIC}(s)
=
\log\left\{
\frac1N\sum_{r=1}^R\sum_{i=1}^{N_r}
\ell_\tau\!\left(
Y_{ri}-\bm X_{ri}^{\T}\hat{\bm\beta}(s)
\right)
\right\}
+\frac{s\log p\log\log N}{N}.
\end{equation}
The first term is the log of the full-data mean loss evaluated at
$\hat{\bm\beta}(s)$, and the second penalizes the number of retained
predictors. To evaluate \eqref{eq11C-full}, the central machine
broadcasts $\hat{\bm\beta}(s)$ and sums the local loss totals returned
by the workers. The selected size is
\begin{equation}\label{eq5_A-full}
\hat s
=
\min\operatorname*{arg\,min}_{1\leq s\leq s_{\max}}
\operatorname{HBIC}(s).
\end{equation}
Algorithm~\ref{alg:2} combines this size comparison with distributed
subset selection and returns the stored fit at the smallest
minimizing size.

\begin{algorithm}[H]
\caption{Adaptive distributed expectile-based subset selection
algorithm ({\sf ADESSA}).}
\label{alg:2}
\begin{algorithmic}[1]

\STATE \textbf{Input:} Distributed data
$\{\mathcal D_r\}_{r=1}^R$, expectile level $\tau$,
maximum candidate model size $s_{\max}$, and maximum number $J$ of local restricted fits.

\FOR{$s=1,\ldots,s_{\max}$}

\STATE Compute and store
$
\bigl(
\hat{\mathcal A}(s),
\hat{\mathcal I}(s),
\hat{\bm\beta}(s)
\bigr)
=
\text{Algorithm~\ref{alg:1}}
\bigl(\{\mathcal D_r\}_{r=1}^R,\tau,s,J\bigr).
$

\STATE Compute the distributed criterion
${\rm HBIC}(s)$ according to \eqref{eq11C-full}.

\ENDFOR

\STATE Set $\displaystyle
\hat s=\min\operatorname*{arg\,min}_{1\le s\le s_{\max}}\operatorname{HBIC}(s)$ as in \eqref{eq5_A-full}.

\STATE Retrieve the stored results at $\hat s$ and set
$
\hat{\mathcal A}=\hat{\mathcal A}(\hat s),
\hat{\mathcal I}=\hat{\mathcal I}(\hat s),
\hat{\bm\beta}=\hat{\bm\beta}(\hat s).
$

\STATE \textbf{Output:}
$\hat{\mathcal A}$,
$\hat{\mathcal I}$, and
$\hat{\bm\beta}$.

\end{algorithmic}
\end{algorithm}

\begin{remark}
The search over $\{1,\ldots,s_{\max}\}$ requires a choice of upper
limit before HBIC selects $\hat s$. For $\ell_0$ regression with $m_0$ observations,
\citet[Section~4]{HuangJiaoLiuLu2018} suggest a search limit
of order $m_0/\log m_0$. Since our subset selection is performed
locally on each worker, we use the smallest local sample size
$N_{\min}=\min_{1\leq r\leq R}N_r$ as a reference.
A practical upper limit satisfies
$s_{\max}\leq\min\{p,\lfloor N_{\min}/\log N_{\min}\rfloor\}$.
A smaller upper limit reduces the number of candidate fits.
\end{remark}

The following conditions govern local support recovery and the
comparison of candidate models by HBIC. Let $\beta_{\min}=\min_{j\in\mathcal A^*}|\beta_j^*|$,
$N_{\min}=\min_{1\leq r\leq R}N_r$, and
$\kappa_N=(\log p)(\log\log N)/N$, with $p\geq2$.
Write $a_\tau=2\min(\tau,1-\tau)$ and $b_\tau=2\max(\tau,1-\tau)$.

\begin{itemize}

 \item[(S1)] There exists a constant $K<\infty$ such that
$\mathbb E[\exp\{t\phi_\tau(\epsilon_{ri})\}\mid\bm X_{ri}]
\leq\exp(K^2t^2/2)$ uniformly in $r$, $i$, and $t\in\mathbb R$.
Moreover, $N^{-1}\sum_{r=1}^R\sum_{i=1}^{N_r}
\mathbb E\{\ell_\tau(\epsilon_{ri})\}\to_p\sigma_\tau^2$
for some $\sigma_\tau^2\in(0,\infty)$.

\item[(S2)] There exist constants $0<c<C<\infty$ such that,
with probability tending to one,
$c\|\bm u\|_2^2\leq
N_r^{-1}\sum_{i=1}^{N_r}(\bm X_{ri}^{\T}\bm u)^2
\leq C\|\bm u\|_2^2$
holds simultaneously for all $r=1,\ldots,R$ and all
$\bm u\in\mathbb R^p$ satisfying
$\|\bm u\|_0\leq2s_{\max}$.

\item[(S3)] The model sizes satisfy
$1\leq s^*\leq s_{\max}$,
$s_{\max}\kappa_N\to0$, and
$s^*=o(\log\log N)$.
For some sequence $\alpha_N\to0$ and a sufficiently large
constant $C_0>0$, the minimum signal satisfies
$\log(p/\alpha_N)/N_{\min}=o(\beta_{\min}^2)$ and
$\beta_{\min}^2\geq C_0\kappa_N$.

\item[(S4)] Define the expectile-weighted Gram matrix
$
\bm H_r(\bm b)=\frac{1}{N_r}\sum_{i=1}^{N_r}
\psi_\tau(Y_{ri}-\bm X_{ri}^{\T}\bm b)
\bm X_{ri}\bm X_{ri}^{\T}.
$
Let $d_-=a_\tau c$ and $d_+=b_\tau C$, using the design bounds in
(S2). For a fixed $c_\mu>0$ satisfying
$\gamma=4(d_+/d_-)^2c_\mu<1$, suppose that, with probability
tending to one,
\[
\max_{1\leq r\leq R}
\sup_{\|\bm b\|_0\leq2s^*}
\max_{j\ne k}
\frac{|H_{r,jk}(\bm b)|}
{\{H_{r,jj}(\bm b)H_{r,kk}(\bm b)\}^{1/2}}
\leq\frac{c_\mu}{2s^*-1}.
\]

\end{itemize}

Condition~(S1) controls fluctuations of the expectile score through
a conditional sub-Gaussian bound, as in high-dimensional sparse
regression \citep{Wainwright2009,HuangJiaoLiuLu2018}. The positive
limiting loss at the true coefficient keeps the reference value for the HBIC log-loss term finite.
Condition~(S2) imposes sparse eigenvalue bounds on the design
matrices \citep{ZhangHuang2008,ZhuEtAl2020ABESS,HuangJiaoLiuLu2018}.
These bounds ensure sufficient curvature of the local expectile
losses along sparse directions, even when the full Gram matrix
is singular.
Condition~(S3) separates the signal requirements for local selection
and HBIC. For local selection,
$\log(p/\alpha_N)/N_{\min}=o(\beta_{\min}^2)$ ensures that the
smallest active coefficient dominates the local score noise, in line
with the minimum-signal analysis of \citet{HuangJiaoLiuLu2018}.
For HBIC, $\beta_{\min}^2\geq C_0\kappa_N$, with $C_0$ sufficiently
large, ensures that the loss increase from omitting an active
predictor outweighs the penalty saved. This use of HBIC follows
\citet{ZhuEtAl2020ABESS}. The restriction $s^*=o(\log\log N)$
controls the comparison with overfitted models, while
$s_{\max}\kappa_N\to0$ keeps the total penalty small uniformly
over candidate sizes.
Condition~(S4) bounds the normalized off-diagonal entries of the
working curvature matrix. It parallels the coherence analysis for least squares
in \citet{HuangJiaoLiuLu2018}. In expectile regression the curvature
used for ranking is evaluated at the current fit, while the change in
the score depends on the curvature integrated between that fit and the
truth. The constant $\gamma$ accounts for both matrices. The proof
shows that each update reduces the largest omitted signal by a factor
of at most $\gamma$, up to the local score error.

\begin{thm}\label{thm:support}
Suppose Conditions~(S1)--(S4) hold and the maximum number of
restricted fits in Algorithm~\ref{alg:bss} satisfies $J\geq s^*+1$.
Then the distributed procedure consistently selects the true model
size and recovers the true active set, with
\begin{equation}\label{eq:selection-recovery}
\mathbb P\{\hat s=s^*,\ \hat{\mathcal A}=\mathcal A^*\}
\rightarrow 1.
\end{equation}
\end{thm}

\begin{remark}
The bound $J\geq s^*+1$ allows one restricted fit on the initial
support and one refit after each of up to $s^*$ support updates.
Since $s^*$ is unknown, setting $J\geq s_{\max}+1$ allows the
same number of fits relative to each candidate model size.
\end{remark}

\section{Poisson subsampling based on the selected model}
\label{subsec:subsampling}

Let $\hat{\mathcal A}$ and $\hat{\bm\beta}_{\hat{\mathcal A}}$
denote the selected predictor set and its pooled coefficient estimate
from Section~\ref{subsec:selection}. We use these quantities to design
a Poisson subsample of expected size $n$ for inference on the
selected coefficients. Worker $r$ holds $N_r$ observations, and
$\sum_{r,i}$ sums over all
$N=\sum_{r=1}^R N_r$ observations. Let $\mathcal D_N$ comprise
the full data and their partition across workers. Given
$\mathcal D_N$, the retention indicators $\eta_{ri}$ are independent
Bernoulli variables with inclusion probabilities $\bm\pi=(\pi_{ri})$.
We write $\mathbb E_\eta$, $\operatorname{Var}_\eta$, and
$\mathbb P_\eta$ for expectation, variance, and probability under
this conditional sampling design.
For $\bm\beta_{\hat{\mathcal A}}\in\mathbb R^{\hat s}$, the
inverse probability weighted loss and its negative gradient are
\[
\begin{aligned}
L_{\bm\pi}(\bm\beta_{\hat{\mathcal A}})
 &=\frac{1}{R}\sum_{r=1}^R\frac{1}{N_r}\sum_{i=1}^{N_r}
   \frac{\eta_{ri}}{\pi_{ri}}\,
   \ell_\tau\!\left(Y_{ri}-\bm X_{ri,\hat{\mathcal A}}^\T
   \bm\beta_{\hat{\mathcal A}}\right),\\
\bm U_{\bm\pi}(\bm\beta_{\hat{\mathcal A}})
 &=-\nabla_{\bm\beta_{\hat{\mathcal A}}}
   L_{\bm\pi}(\bm\beta_{\hat{\mathcal A}})
 =\frac{1}{R}\sum_{r=1}^R\frac{1}{N_r}\sum_{i=1}^{N_r}
   \frac{\eta_{ri}}{\pi_{ri}}\,
   \bm g_{ri}(\bm\beta_{\hat{\mathcal A}}),
\end{aligned}
\]
where
$\bm g_{ri}(\bm\beta_{\hat{\mathcal A}})
=\phi_\tau(Y_{ri}-\bm X_{ri,\hat{\mathcal A}}^\T
\bm\beta_{\hat{\mathcal A}})\bm X_{ri,\hat{\mathcal A}}$.
The weighted subsample estimate minimizes
$L_{\bm\pi}(\bm\beta_{\hat{\mathcal A}})$ and therefore solves
$\bm U_{\bm\pi}(\bm\beta_{\hat{\mathcal A}})=\bm 0$.

Following \citet{LiXiaZhang2024Expectile}, we compare sampling
allocations by the conditional variability of the coefficient
estimates. The weighted subsample fit depends on the inclusion
indicators through both the score and its curvature, which makes
its covariance difficult to express directly in terms of $\bm\pi$.
To obtain a criterion for choosing $\bm\pi$ before sampling, we
approximate the weighted fit by one update from the pooled estimate.
Write the weighted fit as
$\hat{\bm\beta}_{\hat{\mathcal A}}+\bm\Delta$, so that
$\bm U_{\bm\pi}(\hat{\bm\beta}_{\hat{\mathcal A}}+\bm\Delta)=\bm 0$.
Let $\hat\epsilon_{ri}=Y_{ri}-\bm X_{ri,\hat{\mathcal A}}^\T
\hat{\bm\beta}_{\hat{\mathcal A}}$ and
$\hat{\bm g}_{ri}=\phi_\tau(\hat\epsilon_{ri})
\bm X_{ri,\hat{\mathcal A}}$. The increment $\bm\Delta$ changes
the residual by $-\bm X_{ri,\hat{\mathcal A}}^\T\bm\Delta$.
Approximating the resulting change in each score contribution
using the working slope $\psi_\tau(\hat\epsilon_{ri})$ gives
\begin{equation}\label{eq:aa}
\begin{aligned}
&\bm U_{\bm\pi}(\hat{\bm\beta}_{\hat{\mathcal A}}+\bm\Delta)
-\bm U_{\bm\pi}(\hat{\bm\beta}_{\hat{\mathcal A}})\\
&\qquad\approx
-\left[
    \frac{1}{R}\sum_{r=1}^R\frac{1}{N_r}\sum_{i=1}^{N_r}
    \frac{\eta_{ri}}{\pi_{ri}}\,
    \psi_\tau(\hat\epsilon_{ri})
    \bm X_{ri,\hat{\mathcal A}}\bm X_{ri,\hat{\mathcal A}}^\T
  \right]\bm\Delta .
\end{aligned}
\end{equation}
To compare allocations using the same curvature, we replace the
matrix in brackets by its conditional mean given $\mathcal D_N$
and $\bm\pi$. Since $\mathbb E_\eta(\eta_{ri}/\pi_{ri})=1$, this
mean equals the full-data working curvature for every allocation
and can be computed before sampling,
\begin{equation}\label{eq:pilot-curvature}
\begin{aligned}
  &\mathbb E_\eta\!\left[
    \frac{1}{R}\sum_{r=1}^R\frac{1}{N_r}\sum_{i=1}^{N_r}
    \frac{\eta_{ri}}{\pi_{ri}}\,
    \psi_\tau(\hat\epsilon_{ri})
    \bm X_{ri,\hat{\mathcal A}}\bm X_{ri,\hat{\mathcal A}}^\T
  \right]\\
  &\qquad =
  \frac{1}{R}\sum_{r=1}^R\frac{1}{N_r}\sum_{i=1}^{N_r}
    \psi_\tau(\hat\epsilon_{ri})
    \bm X_{ri,\hat{\mathcal A}}\bm X_{ri,\hat{\mathcal A}}^\T
  \equiv \hat{\bm D}_{\hat{\mathcal A}} .
\end{aligned}
\end{equation}
With this curvature, we choose $\bm\Delta$ to set the approximate
score at the updated coefficients to zero,
$\bm U_{\bm\pi}(\hat{\bm\beta}_{\hat{\mathcal A}})
-\hat{\bm D}_{\hat{\mathcal A}}\bm\Delta=\bm 0$.
If $\hat{\bm D}_{\hat{\mathcal A}}$ is invertible, solving for
$\bm\Delta$ and adding it to the pooled estimate gives the one-step
approximation
\begin{equation}\label{eq:design-one-step}
  \bm\beta_{\hat{\mathcal A}}^{\rm lin}(\bm\pi)
  =\hat{\bm\beta}_{\hat{\mathcal A}}
   +\hat{\bm D}_{\hat{\mathcal A}}^{-1}
    \bm U_{\bm\pi}(\hat{\bm\beta}_{\hat{\mathcal A}}).
\end{equation}

Given $\mathcal D_N$ and $\bm\pi$, the pooled estimate and inverse
curvature in \eqref{eq:design-one-step} are fixed. We therefore
first compute the covariance of the subsample score,
$
\bm U_{\bm\pi}(\hat{\bm\beta}_{\hat{\mathcal A}})
=\frac{1}{R}\sum_{r=1}^R\frac{1}{N_r}\sum_{i=1}^{N_r}
  \frac{\eta_{ri}}{\pi_{ri}}\,\hat{\bm g}_{ri}.
$
In each summand, only the inclusion indicator is random.
Conditional independence makes the cross-covariances zero, so we
sum the covariance terms for individual observations. Using
$\operatorname{Var}_\eta(\eta_{ri})=\pi_{ri}(1-\pi_{ri})$, we obtain
\[
\begin{aligned}
\operatorname{Var}_\eta
 \{\bm U_{\bm\pi}(\hat{\bm\beta}_{\hat{\mathcal A}})\}
&=\frac{1}{R^2}\sum_{r=1}^R\frac{1}{N_r^2}\sum_{i=1}^{N_r}
  \operatorname{Var}_\eta(\eta_{ri}/\pi_{ri})\,
  \hat{\bm g}_{ri}\hat{\bm g}_{ri}^\T\\
&=\frac{1}{R^2}\sum_{r=1}^R\frac{1}{N_r^2}\sum_{i=1}^{N_r}
  \frac{1-\pi_{ri}}{\pi_{ri}}\,
  \hat{\bm g}_{ri}\hat{\bm g}_{ri}^\T.
\end{aligned}
\]
In \eqref{eq:design-one-step}, the coefficient increment is the
score multiplied by the fixed symmetric matrix
$\hat{\bm D}_{\hat{\mathcal A}}^{-1}$. Multiplying the score
covariance on both sides by this matrix gives the exact
conditional covariance of the one-step approximation. Writing
$\bm v_{ri}=N_r^{-1}\hat{\bm D}_{\hat{\mathcal A}}^{-1}
\hat{\bm g}_{ri}$, we have
\begin{equation}\label{eq:pilot-sampling-covariance}
\begin{aligned}
  \hat{\bm V}_{\hat{\mathcal A}}(\bm\pi)
  &:=\operatorname{Var}_\eta
     \{\bm\beta_{\hat{\mathcal A}}^{\rm lin}(\bm\pi)\}\\
  &=\hat{\bm D}_{\hat{\mathcal A}}^{-1}
    \operatorname{Var}_\eta
    \{\bm U_{\bm\pi}(\hat{\bm\beta}_{\hat{\mathcal A}})\}
    \hat{\bm D}_{\hat{\mathcal A}}^{-1}\\
  &=\frac1{R^2}\sum_{r=1}^R\sum_{i=1}^{N_r}
    \frac{1-\pi_{ri}}{\pi_{ri}}\,\bm v_{ri}\bm v_{ri}^\T .
\end{aligned}
\end{equation}
The diagonal entries of $\hat{\bm V}_{\hat{\mathcal A}}(\bm\pi)$
in \eqref{eq:pilot-sampling-covariance} are the conditional
variances of the individual one-step coefficient estimates.
To compare sampling allocations by their overall precision, we
sum these variances by taking the trace. Since
$\operatorname{tr}(\bm v_{ri}\bm v_{ri}^\T)=\|\bm v_{ri}\|_2^2$,
we write
$
  \hat h_{ri}
  =\|\bm v_{ri}\|_2
  =\frac{|\phi_\tau(\hat\epsilon_{ri})|}{N_r}
    \left\|\hat{\bm D}_{\hat{\mathcal A}}^{-1}
    \bm X_{ri,\hat{\mathcal A}}\right\|_2
$.
The resulting sum of conditional variances is
\begin{equation}\label{eq:allocation-trace}
  \operatorname{tr}\{\hat{\bm V}_{\hat{\mathcal A}}(\bm\pi)\}
  =\frac1{R^2}\sum_{r=1}^R\sum_{i=1}^{N_r}
    \left(\frac1{\pi_{ri}}-1\right)\hat h_{ri}^2 .
\end{equation}
The full data determine $\hat h_{ri}$, while $\pi_{ri}$ controls
how much observation $(r,i)$ contributes to the sum. Increasing
$\pi_{ri}$ reduces this contribution when $\hat h_{ri}>0$.
We therefore choose the inclusion probabilities to minimize
\eqref{eq:allocation-trace} subject to the sampling budget and
the probability bounds.
Here $\hat h_{ri}$ measures the magnitude of observation $(r,i)$'s
contribution to the coefficient update. These quantities are
computed from the full data, so the criterion depends on the
candidate probabilities $\bm\pi$ and can be minimized before
drawing the subsample.

For $0<n<N$, the expected subsample size constraint is
$\sum_{r,i}\pi_{ri}=n$. To control the inverse probability weights,
we impose the lower bound $\pi_{\min}=\rho n/N$, with $0<\rho<1$.
Removing the additive constant and the common positive factor
from \eqref{eq:allocation-trace} gives
\begin{equation}\label{eq:floor-allocation-problem}
\min_{\bm\pi}\ \sum_{r,i}\frac{\hat h_{ri}^2}{\pi_{ri}}
\qquad\text{subject to}\qquad
\sum_{r,i}\pi_{ri}=n,\quad
\pi_{\min}\leq\pi_{ri}\leq1.
\end{equation}
For a fixed multiplier $\lambda>0$ on the size constraint, we
minimize $\hat h_{ri}^2/\pi_{ri}+\lambda\pi_{ri}$ over
$[\pi_{\min},1]$ for each observation. When $\hat h_{ri}>0$,
the unconstrained minimum is at $\hat h_{ri}/\sqrt{\lambda}$,
which we clip to the feasible interval. When $\hat h_{ri}=0$,
the minimum is at $\pi_{\min}$. Thus, whenever the clipping
rule can meet the size constraint, the optimal probabilities are
\begin{equation}\label{eq:stableprob}
  \hat\pi_{ri}
  = \min\!\left\{1,\,
      \max\!\left\{\pi_{\min},\,c_1\hat h_{ri}\right\}
    \right\},
  \qquad
  \sum_{r=1}^{R}\sum_{i=1}^{N_r}\hat\pi_{ri}=n,
\end{equation}
where $c_1=1/\sqrt{\lambda}$. This allocation is optimal because
the multiplier adds the same term $\lambda n$ to the objective
for every feasible allocation.

We choose $c_1$ to satisfy the size constraint whenever the
clipping rule can attain it. If $\sum_{r,i}\hat h_{ri}>0$
and the proportional allocation satisfies both bounds, then
$c_1=n/\sum_{r,i}\hat h_{ri}$. Otherwise, the sum of the clipped
probabilities is continuous and nondecreasing in $c_1$, starting at
$N\pi_{\min}<n$. Its maximum is reached when all observations with
$\hat h_{ri}>0$ have probability one and the others remain at
$\pi_{\min}$. If this maximum exceeds $n$, bisection gives a
$c_1$ for which the sum is $n$. If the maximum is at most $n$,
we set $\hat\pi_{ri}=1$ for $\hat h_{ri}>0$ and divide the remaining
budget equally among observations with $\hat h_{ri}=0$. This
minimizes each positive term in \eqref{eq:floor-allocation-problem},
while the other terms are zero.

Given the resulting probabilities, draw
$U_{ri}\sim\operatorname{Unif}(0,1)$ independently across observations
and independently of $\mathcal D_N$. Worker $r$ retains the records
selected by
\begin{equation}\label{eq:poisson-draw}
\eta_{ri}=\mathbb I\{U_{ri}\leq\hat\pi_{ri}\},
\qquad
\mathcal S_r=\{i:\eta_{ri}=1\}.
\end{equation}
The retained observations and their inclusion probabilities are
used for inference in Section~\ref{sec:el}.

\begin{thm}\label{thm:poisson-design}
Suppose $\hat{\bm D}_{\hat{\mathcal A}}$ is positive definite,
$0<n<N$, and $0<\rho<1$. Conditional on $\mathcal D_N$, the
allocation $\hat{\bm\pi}$ defined above with $\sum_{r,i}\hat\pi_{ri}=n$
minimizes $\operatorname{tr}\{\hat{\bm V}_{\hat{\mathcal A}}(\bm\pi)\}$
over the designs in \eqref{eq:floor-allocation-problem}.
For the Poisson draw in \eqref{eq:poisson-draw}, the realized
subsample size $m=\sum_{r,i}\eta_{ri}$ satisfies
$
  \mathbb E_\eta(m)=n,
  \operatorname{Var}_\eta(m)
  =\sum_{r,i}\hat\pi_{ri}(1-\hat\pi_{ri})\leq n.
$
Hence, by Chebyshev's inequality, for every $t>0$,
$
  \mathbb P_\eta\!\left(\left|\frac{m}{n}-1\right|>t\right)
  \leq \frac{1}{nt^2}.
$
\end{thm}

\begin{remark}
On the design event in (S2), the matrix
$N_r^{-1}\sum_{i=1}^{N_r}
\bm X_{ri,\hat{\mathcal A}}\bm X_{ri,\hat{\mathcal A}}^\T$
is positive definite for each worker $r$. The positive working
weights $\psi_\tau(\hat\epsilon_{ri})$ then ensure that the
full-data curvature $\hat{\bm D}_{\hat{\mathcal A}}$ is
positive definite.
Algorithm~\ref{alg:poisson} allows
$\big|\sum_{r,i}\hat\pi_{ri}-n\big|\leq\varepsilon_{\rm sam}$,
so $\big|\mathbb E_\eta(m)-n\big|\leq\varepsilon_{\rm sam}$ and
$\operatorname{Var}_\eta(m)\leq n+\varepsilon_{\rm sam}$.
If $\varepsilon_{\rm sam}=o(n)$, then $m/n$ still converges to
one in conditional probability.
\end{remark}

\begin{algorithm}
\caption{Distributed Poisson subsampling based on the selected model}
\label{alg:poisson}
\begin{algorithmic}[1]

\STATE \textbf{Input:} Local data $\mathcal D_r$ on worker $r$,
selected set $\hat{\mathcal A}$, pooled estimate
$\hat{\bm\beta}_{\hat{\mathcal A}}$, expectile level $\tau$,
expected subsample size $0<n<N$, $0<\rho<1$, and tolerance
$0<\varepsilon_{\rm sam}<n$.

\STATE The central machine broadcasts $\hat{\mathcal A}$,
$\hat{\bm\beta}_{\hat{\mathcal A}}$, $\tau$, and
$\pi_{\min}=\rho n/N$. Each worker computes its fitted residuals
and sends the local curvature $\hat{\bm D}_{r,\hat{\mathcal A}}$,
obtained by averaging the working curvature contributions of its
$N_r$ observations at the pooled fit.

\STATE The central machine takes the equally weighted average of
the local matrices to obtain the full-data curvature in
\eqref{eq:pilot-curvature}. Under the positive-definiteness
condition of Theorem~\ref{thm:poisson-design}, it broadcasts
$\hat{\bm D}_{\hat{\mathcal A}}^{-1}$. Each worker computes
$\hat h_{ri}$ from the definition preceding
\eqref{eq:allocation-trace} and reports the number of observations
with $\hat h_{ri}>0$.

\STATE Let $F_1(c)=\sum_{r,i}\min\{1,\max\{\pi_{\min},c\hat h_{ri}\}\}$.
Using the worker counts, the central machine computes its maximum
over $c\geq0$, which is attained when every observation with
$\hat h_{ri}>0$ has probability $1$ and every observation with
$\hat h_{ri}=0$ has probability $\pi_{\min}$.

\IF{the maximum of $F_1(c)$ is at most $n$}
    \STATE Each worker sets $\hat\pi_{ri}=1$ for its observations
    with $\hat h_{ri}>0$. The central machine subtracts the total
    number of these observations from $n$, divides the remainder
    by the number of observations with $\hat h_{ri}=0$, and
    broadcasts the resulting common probability for those
    observations.
\ELSE
    \STATE Evaluate $F_1(c)$ by broadcasting $c$ and summing the worker
    totals $\sum_{i=1}^{N_r}\min\{1,\max\{\pi_{\min},c\hat h_{ri}\}\}$.

    \STATE Set $l=0$ and $u=1$, and compute $F_1(u)$.
    \WHILE{$F_1(u)<n$}
        \STATE Replace $u$ by $2u$ and recompute $F_1(u)$.
    \ENDWHILE

    \STATE The interval now satisfies $F_1(l)\leq n\leq F_1(u)$.
    Set $c=u$.
    \WHILE{$|F_1(c)-n|>\varepsilon_{\rm sam}$}
        \STATE Set $c=(l+u)/2$ and compute $F_1(c)$.
        If $F_1(c)<n$, set $l=c$. Otherwise, set $u=c$.
    \ENDWHILE
    \STATE The central machine broadcasts the final $c$ as $c_1$.
    Each worker computes $\hat\pi_{ri}$ using the clipping rule in
    \eqref{eq:stableprob}.
\ENDIF

\STATE Each worker draws $\mathcal S_r$ using
\eqref{eq:poisson-draw} with uniforms drawn independently across
observations and independently of $\mathcal D_N$.

\STATE \textbf{Output:} $\mathcal S=(\mathcal S_1,\ldots,\mathcal S_R)$.
Each worker stores the selected records and their inclusion
probabilities $\hat\pi_{ri}$ for $i\in\mathcal S_r$ for subsequent
weighted inference.

\end{algorithmic}
\end{algorithm}

\section{Empirical likelihood on the Poisson subsample}\label{sec:el}

We use the Poisson subsample to estimate the coefficients of the
selected model and quantify their uncertainty. Let $\hat{\mathcal A}$
be the predictor set selected in Section~\ref{subsec:selection}.
Section~\ref{subsec:subsampling} provides the subsample
$\mathcal S=(\mathcal S_1,\ldots,\mathcal S_R)$ and the inclusion
probability $\hat\pi_{ri}$ for each retained observation
$i\in\mathcal S_r$. Because observations are retained with unequal
probabilities, we weight their score contributions by the inverse
inclusion probabilities to recover the full-data mean score on
each worker in conditional expectation.

Write $\hat s=|\hat{\mathcal A}|$ and let
$\Theta_{\hat{\mathcal A}}\subset\mathbb R^{\hat s}$ be a prespecified
compact convex parameter set. For
$\bm\beta_{\hat{\mathcal A}}\in\Theta_{\hat{\mathcal A}}$, define
$u_{ri}(\bm\beta_{\hat{\mathcal A}})
=Y_{ri}-\bm X_{ri,\hat{\mathcal A}}^\T\bm\beta_{\hat{\mathcal A}}$.
The observation score and the inverse probability weighted score
on worker $r$ are
$
\bm g_{ri}(\bm\beta_{\hat{\mathcal A}})
 =\phi_\tau\{u_{ri}(\bm\beta_{\hat{\mathcal A}})\}
   \bm X_{ri,\hat{\mathcal A}},
\bm V_r(\bm\beta_{\hat{\mathcal A}})
 =\bm V_{r,\hat{\mathcal A}}
   (\bm\beta_{\hat{\mathcal A}};\hat{\bm\pi})
 =\frac{1}{N_r}\sum_{i\in\mathcal S_r}
   \frac{\bm g_{ri}(\bm\beta_{\hat{\mathcal A}})}{\hat\pi_{ri}}.
$
For a fixed $\bm\beta_{\hat{\mathcal A}}$, the score contributions
and inclusion probabilities are fixed given $\mathcal D_N$.
Writing the subsample sum over all $N_r$ observations using the
inclusion indicators $\eta_{ri}$ gives
\[
\begin{aligned}
\mathbb E_\eta\{\bm V_r(\bm\beta_{\hat{\mathcal A}})\}
&=\mathbb E_\eta\!\left[
  \frac{1}{N_r}\sum_{i=1}^{N_r}
  \frac{\eta_{ri}}{\hat\pi_{ri}}\,
  \bm g_{ri}(\bm\beta_{\hat{\mathcal A}})
  \right]\\
&=\frac{1}{N_r}\sum_{i=1}^{N_r}
  \frac{\mathbb E_\eta(\eta_{ri})}{\hat\pi_{ri}}\,
  \bm g_{ri}(\bm\beta_{\hat{\mathcal A}})\\
&=\frac{1}{N_r}\sum_{i=1}^{N_r}
  \bm g_{ri}(\bm\beta_{\hat{\mathcal A}}),
\end{aligned}
\]
where the last equality follows from
$\mathbb E_\eta(\eta_{ri})=\hat\pi_{ri}$. On the true support, the
residual at $\bm\beta_0=\bm\beta^*_{\mathcal A^*}$ is $\epsilon_{ri}$,
and the expectile model implies
$\mathbb E\{\phi_\tau(\epsilon_{ri})
\bm X_{ri,\mathcal A^*}\}=\bm0$. By iterated expectation, the
inverse probability weighted score on each worker has mean zero
at $\bm\beta_0$ on the true support under the joint law of the
data and the sampling indicators. This property motivates using
the worker scores as moment constraints in the empirical likelihood
(EL) ratio on the selected support,
\[
\mathcal R_{\mathcal S,\hat{\mathcal A}}
  (\bm\beta_{\hat{\mathcal A}};\hat{\bm\pi})
 =\max\left\{\prod_{r=1}^R(Rw_r)\,\middle|\,
   w_r\geq0,\ \sum_{r=1}^R w_r=1,\
   \sum_{r=1}^R w_r\bm V_r(\bm\beta_{\hat{\mathcal A}})=\bm0
   \right\}.
\]
Let $\ell_{\mathcal S,\hat{\mathcal A}}
=-\log\mathcal R_{\mathcal S,\hat{\mathcal A}}$.
The EL point estimator is
\begin{equation}\label{add:EL-estimator}
\hat{\bm\beta}^{\rm EL}_{\hat{\mathcal A}}
 \in\arg\min_{\bm\beta_{\hat{\mathcal A}}\in\Theta_{\hat{\mathcal A}}}
 \ell_{\mathcal S,\hat{\mathcal A}}
   (\bm\beta_{\hat{\mathcal A}};\hat{\bm\pi}).
\end{equation}
Direct minimization of \eqref{add:EL-estimator} involves two
nested problems. The outer problem searches over coefficient
vectors, while the inner problem finds the worker masses that
maximize the EL ratio subject to the moment constraint at each
trial vector. Changing the coefficients changes the worker scores
and hence the constraint on the masses. Thus, a single evaluation
of the outer objective can require solving a nonlinear equation
for the EL multiplier. Repeating this inner solve throughout
the search makes direct minimization computationally demanding.
For point estimation, the arithmetic--geometric mean inequality
gives a simpler route. Since the masses sum to one,
$\prod_{r=1}^R(Rw_r)\leq1$, with equality only at $w_r=1/R$ for
every $r$. Equal worker masses satisfy the EL moment constraint exactly when
the average worker score is zero:
\begin{equation}\label{eq:el-mean-score}
\bar{\bm V}_{\hat{\mathcal A}}(\bm\beta_{\hat{\mathcal A}})
 =\frac1R\sum_{r=1}^R\bm V_r(\bm\beta_{\hat{\mathcal A}})
 =\bm0.
\end{equation}
At any root in $\Theta_{\hat{\mathcal A}}$, the EL ratio attains
its upper bound of one. Thus, whenever such a root exists, we
obtain an EL point estimate by minimizing the following convex
weighted expectile loss over $\Theta_{\hat{\mathcal A}}$:
\begin{equation}\label{eq:el-weighted-loss}
Q_{\mathcal S}(\bm\beta_{\hat{\mathcal A}})
 =\frac1R\sum_{r=1}^R\frac1{N_r}\sum_{i\in\mathcal S_r}
   \frac{\ell_\tau\{u_{ri}(\bm\beta_{\hat{\mathcal A}})\}}
        {\hat\pi_{ri}}.
\end{equation}
The gradient of this loss is
$-\bar{\bm V}_{\hat{\mathcal A}}(\bm\beta_{\hat{\mathcal A}})$,
so its minimizers over $\Theta_{\hat{\mathcal A}}$ coincide with
the score roots in that set whenever a root exists there.
With the inclusion probabilities held fixed, its gradient is
$\nabla Q_{\mathcal S}(\bm\beta_{\hat{\mathcal A}})
=-\bar{\bm V}_{\hat{\mathcal A}}(\bm\beta_{\hat{\mathcal A}})$.
If a score root exists in $\Theta_{\hat{\mathcal A}}$, convexity
ensures that minimizing \eqref{eq:el-weighted-loss} over this set
yields an EL point estimate. We initialize the Newton iteration at
the pooled restricted fit,
$\bm\beta_{\hat{\mathcal A}}^{(0)}=\hat{\bm\beta}_{\hat{\mathcal A}}$.
At each iterate, the center averages the worker scores and stops
when the norm of the average score is within the prescribed
tolerance. Otherwise, it averages the local working curvatures to
obtain
$
\bm D_{\mathcal S}(\bm\beta_{\hat{\mathcal A}})
 =\frac1R\sum_{r=1}^R\frac1{N_r}\sum_{i\in\mathcal S_r}
   \frac{\psi_\tau\{u_{ri}(\bm\beta_{\hat{\mathcal A}})\}}
        {\hat\pi_{ri}}\,
   \bm X_{ri,\hat{\mathcal A}}\bm X_{ri,\hat{\mathcal A}}^\T.
$
The resulting full Newton update is
\begin{equation}\label{eq:el-newton-update}
\bm\beta_{\hat{\mathcal A}}^{(t+1)}
 =\bm\beta_{\hat{\mathcal A}}^{(t)}
 +\bigl[\bm D_{\mathcal S}
   (\bm\beta_{\hat{\mathcal A}}^{(t)})\bigr]^{-1}
  \bar{\bm V}_{\hat{\mathcal A}}
   (\bm\beta_{\hat{\mathcal A}}^{(t)}).
\end{equation}
Starting at the pooled restricted fit
$\hat{\bm\beta}_{\hat{\mathcal A}}$, we apply this update to solve
the weighted subsample score equation \eqref{eq:el-mean-score}.
When the iteration converges to a root in $\Theta_{\hat{\mathcal A}}$,
we take that root as the EL point estimate
$\hat{\bm\beta}^{\rm EL}_{\hat{\mathcal A}}$. Equal worker masses
satisfy the EL moment constraint at this estimate, so the negative
log EL ratio attains its minimum of zero. This minimum provides
the common baseline for profile inference.

We use profile EL to assess candidate values for a prespecified
target $\bm v_0=\bm C_N\bm\beta^*$, where
$\bm C_N\in\mathbb R^{q\times p}$. For a single coefficient, $q=1$
and $\bm C_N$ selects that coefficient. For joint inference, the
rows of $\bm C_N$ select several coefficients or specify linear
combinations of them. Let $\bm L=\bm C_{N,\hat{\mathcal A}}$ denote
the restriction of $\bm C_N$ to the selected predictors. For each
candidate $\bm v$, we minimize the negative log EL ratio over
coefficient vectors in $\Theta_{\hat{\mathcal A}}$ that satisfy
$\bm L\bm\beta_{\hat{\mathcal A}}=\bm v$. This restriction may
exclude all roots of the average score equation, in which case
equal worker masses are infeasible throughout the restricted set.

To evaluate the objective at a trial vector
$\bm\beta_{\hat{\mathcal A}}$ for which $\bm0$ lies in the interior
of the convex hull of the worker scores
$\{\bm V_r(\bm\beta_{\hat{\mathcal A}})\}_{r=1}^R$, we solve
\[
\sum_{r=1}^R
\frac{\bm V_r(\bm\beta_{\hat{\mathcal A}})}
     {1+\bm\lambda^\T\bm V_r(\bm\beta_{\hat{\mathcal A}})}
=\bm0
\]
over $\bm\lambda$ such that all denominators are positive. The
solution gives the maximizing masses
$w_r=\{R(1+\bm\lambda^\T
\bm V_r(\bm\beta_{\hat{\mathcal A}}))\}^{-1}$, $r=1,\ldots,R$.
Substituting these masses into the EL ratio and taking its negative
logarithm gives
\[
\ell_{\mathcal S,\hat{\mathcal A}}
(\bm\beta_{\hat{\mathcal A}};\hat{\bm\pi})
=\sum_{r=1}^R\log\{1+\bm\lambda^\T
\bm V_r(\bm\beta_{\hat{\mathcal A}})\}.
\]
The profile statistic compares the minimum of this objective under
the candidate restriction with its value at the EL point estimate
$\hat{\bm\beta}^{\rm EL}_{\hat{\mathcal A}}$. Specifically,
\[
W_{n,\hat{\mathcal A}}(\bm v;\hat{\bm\pi})
=2\Big\{
\inf_{\substack{\bm\beta_{\hat{\mathcal A}}\in\Theta_{\hat{\mathcal A}}\\
                 \bm L\bm\beta_{\hat{\mathcal A}}=\bm v}}
\ell_{\mathcal S,\hat{\mathcal A}}
      (\bm\beta_{\hat{\mathcal A}};\hat{\bm\pi})
-\ell_{\mathcal S,\hat{\mathcal A}}
      (\hat{\bm\beta}^{\rm EL}_{\hat{\mathcal A}};\hat{\bm\pi})
\Big\}.
\]
If the restricted set contains a score root, both terms are zero.
We form a confidence set by retaining candidate values whose
profile statistics do not exceed the asymptotic critical value
given by the Wilks result below. This gives a marginal confidence
set for a single coefficient or a joint confidence region for the
target vector.

To derive the sampling distributions of the estimator and the EL
statistics after selection, we first analyze the procedure on the
true support. We apply the same fitting and sampling rules on
$\mathcal A^*$ using the same full data and Poisson random numbers
as in the selected procedure. This construction makes the two
procedures coincide on the event of exact support recovery. Denote
the resulting inclusion probabilities and average worker score by
$\pi_{ri}^o$ and $\bar{\bm V}^o$. Let $N=\sum_r N_r$, let $n$ be
the expected subsample size, and set $a_r=N/(RN_r)$ and
$\bm g_{ri}=\phi_\tau(\epsilon_{ri})\bm X_{ri,\mathcal A^*}$.
The conditional covariance describes the variation in the average
score induced by Poisson sampling, and the population curvature
determines how this score variation translates into variation in the
coefficient estimator. With the covariance scaled by the expected
subsample size, these two quantities are
\begin{align*}
\bm\Omega_N
 &=n\operatorname{Var}_\eta\{\bar{\bm V}^o(\bm\beta_0)\}
   =\frac n{R^2}\sum_r\frac1{N_r^2}\sum_{i=1}^{N_r}
   \frac{1-\pi_{ri}^o}{\pi_{ri}^o}\bm g_{ri}\bm g_{ri}^\T ,
      \\
\bm D_N
 &=\frac1R\sum_r\frac1{N_r}\sum_{i=1}^{N_r}
   \mathbb E\{\psi_\tau(\epsilon_{ri})
      \bm X_{ri,\mathcal A^*}\bm X_{ri,\mathcal A^*}^\T\}.
\end{align*}
Assume $s^*=|\mathcal A^*|$ is fixed, $n,R\to\infty$, $n/N\to0$, and
$R^{-1}\sum_{r=1}^R a_r^3\leq C$ for a constant $C$ independent of $N$.
The fixed compact convex set $\Theta_{\mathcal A^*}$ contains a ball of
fixed radius $r_\Theta>0$ centered at $\bm\beta_0$. Conditional on the
full data and presampling fits, the inclusion indicators are independent
Bernoulli variables with $\pi_{ri}^o\geq\rho n/N$ for fixed $0<\rho<1$.
We allow $\sum_{r,i}\pi_{ri}^o=n\{1+o_p(1)\}$ to accommodate numerical
calibration of the budget $n$.

\begin{itemize}
\item[(C1)] Uniformly in $(r,i)$,
$\mathbb E\|\bm g_{ri}\|^4+\mathbb E\|\bm X_{ri,\mathcal A^*}\|^8\leq C$.
The conditional density of $\epsilon_{ri}$ given $\bm X_{ri,\mathcal A^*}$
is uniformly bounded in a fixed neighborhood of zero.
\item[(C2)] $\bm\Omega_N\to_p\bm\Omega$, where $\bm\Omega$ is
deterministic and positive definite.
\item[(C3)] $\bm D_N\to_p\bm D_0$, where $\bm D_0$ is deterministic
and positive definite.
\end{itemize}

The full-data average score at $\bm\beta_0$ has variance $O(N^{-1})$
by the worker-size and moment bounds, so its fluctuation is negligible
on the $\sqrt n$ scale. Write
$\bm\Sigma=\bm D_0^{-1}\bm\Omega\bm D_0^{-\T}$.
Under the conditions of Theorem~\ref{thm:support}, the selected and true-support procedures coincide with probability tending to one because support recovery holds with probability tending to one and the two procedures use the same Poisson random numbers on that event. The following results therefore apply to the selected model.

\begin{thm}\label{add:th-estimation}
Assume conditions (S1)--(S4) and (C1)--(C3) hold. With probability tending
to one, \eqref{eq:el-mean-score} has a unique interior root, which equals
the EL estimator in \eqref{add:EL-estimator}. Let
$\tilde{\bm\beta}^{\rm EL}\in\mathbb R^p$ be the estimator extended by
zeros outside $\hat{\mathcal A}$, and set
$\bm d_N=\tilde{\bm\beta}^{\rm EL}_{\mathcal A^*}-\bm\beta_0$. Then
$
\bm d_N=\bm D_0^{-1}\bar{\bm V}^o(\bm\beta_0)+o_p(n^{-1/2}),
$
$\sqrt n\,\bm d_N\xrightarrow{d}N_{s^*}(\bm0,\bm\Sigma).
$
\end{thm}

Theorem~\ref{add:th-estimation} identifies the fitted score root and
gives its first-order sampling distribution. Inverting an EL test also
requires a critical value for the increase in the objective under the
true restriction. The following Wilks limits provide that value.

\begin{thm}\label{add:th-wilks}\label{add:th-profile}
Under the conditions of Theorem~\ref{add:th-estimation},
$
2\ell_{\mathcal S,\hat{\mathcal A}}
  (\bm\beta^*_{\hat{\mathcal A}};\hat{\bm\pi})
  \xrightarrow{d}\chi^2_{s^*}.
$
If $\bm C_{N,\mathcal A^*}$ is fixed and has full row rank $q$, then
$
W_{n,\hat{\mathcal A}}(\bm v_0;\hat{\bm\pi})\xrightarrow{d}\chi^2_q .
$
\end{thm}

Theorem~\ref{add:th-profile} justifies inversion of the profile
statistic at the $\chi^2_{q,1-\alpha}$ cutoff, with one degree of
freedom for a single coefficient. The computational difficulty lies in evaluating the profile statistic
along the confidence boundary. Although the unrestricted minimum
is computed once, each candidate value imposes a different
restriction. Unless the restriction determines all coefficients,
we must optimize over the remaining coefficients, and each trial
vector in that search can require a new multiplier solve. The
average-score shortcut used for the unrestricted estimate applies
only if the restriction admits a score root.

To evaluate all candidates from one observed fit, we adapt the EL
construction for a mean in \citet{Owen1988}. We linearize the
weighted score equation at the unrestricted estimate and represent
the resulting approximation to the target by a weighted mean of
record-level pseudo-observations.
Index the $m$ retained records by $k$. Let
$\hat{\bm v}=\bm L\hat{\bm\beta}^{\rm EL}_{\hat{\mathcal A}}$
be the estimate of the target and
$\hat{\bm D}=\bm D_{\mathcal S}(\hat{\bm\beta}^{\rm EL}_{\hat{\mathcal A}})$
the working curvature at the observed fit. For record $k$, with
original indices $(r_k,i_k)$, let
$\hat{\bm c}_k=\bm g_{r_k i_k}(\hat{\bm\beta}^{\rm EL}_{\hat{\mathcal A}})
 /(R N_{r_k}\hat\pi_{r_k i_k})$
denote its contribution to the average score. For masses $p_k\geq0$
with $\sum_k p_k=1$, let $\bm\beta(p)$ be the fit obtained by
multiplying the original fitting weight of record $k$ by $mp_k$.
Equal masses recover the observed fit. To assess a candidate
contrast $\bm v$, we seek masses for which
$\bm L\bm\beta(p)=\bm v$. This constraint depends on the masses
through the solution of the reweighted score equation.

To make this dependence explicit, we linearize the target estimate
around the equal masses. Reweighting changes the score at the
observed fit by $m\sum_k(p_k-1/m)\hat{\bm c}_k$. Multiplication by
$\hat{\bm D}^{-1}$ gives the first-order change in the coefficients,
and multiplication by $\bm L$ gives the corresponding change in
the contrast. Define
$
\bm Y_k=\hat{\bm v}+m\bm L\hat{\bm D}^{-1}
(\hat{\bm c}_k-\bar{\bm c}),
\bar{\bm c}=m^{-1}\sum_{k=1}^m\hat{\bm c}_k .
$
Centering ensures that $m^{-1}\sum_k\bm Y_k=\hat{\bm v}$. For
general masses, $\sum_k p_k=1$ gives
$
\bm L\bm\beta(p)
\approx
\hat{\bm v}
+m\bm L\hat{\bm D}^{-1}\sum_k(p_k-1/m)\hat{\bm c}_k
=\sum_k p_k\bm Y_k .
$
Thus, requiring $\sum_k p_k\bm Y_k=\bm v$ imposes the candidate
value on the first-order approximation to the reweighted target estimate.
The pseudo-observations $\bm Y_k$ are computed once from the
observed fit and reused for every candidate. For each $\bm v$
in the interior of their convex hull, evaluating the projected
EL statistic then requires only a $q$-dimensional multiplier
solve. The statistic measures the empirical likelihood loss from
imposing this mean constraint,
\[T_{m,\bm L}(\bm v)
 =-2\log\max\left\{\prod_{k=1}^m(mp_k):\,
    p_k\geq0,\ \sum_{k=1}^m p_k=1,\
    \sum_{k=1}^m p_k\bm Y_k=\bm v\right\}.
\]
At $\hat{\bm v}$, equal masses satisfy the constraint and the
statistic is zero.

For joint inference, we compare $T_{m,\bm L}(\bm v)$ with an
upper-tail cutoff. For a single coefficient $j$, let $T_{m,j}(v)$
denote the projected EL statistic with $\bm L$ selecting that
coefficient. Inverting $T_{m,j}(v)$ with a single cutoff applies
the same threshold whether $\hat\beta_j$ lies above or below the
candidate value $v$. To allow separate calibration of the two
tails, we apply the scalar signed-root transformation of
\citet{DiCiccioRomano1989},
\[
R_j(v)=\operatorname{sign}(\hat\beta_j-v)\sqrt{T_{m,j}(v)} .
\]
The sign distinguishes an estimate above the candidate value from
one below it, a directional interpretation also used by
\citet{Garg2026} for ordered bivariate means. Separate lower and
upper quantiles of the signed root allow departures in these two
directions to have different critical magnitudes when its sampling
distribution is asymmetric.

Following the bootstrap calibration principle of \citet{Owen1988},
we calibrate the statistics using $B$ independent bootstrap
samples of size $m$ drawn uniformly with replacement from the
observed subsample. In each draw, we keep the selected set and the original fitting weights, refit the model once, and use its curvature and pseudo-observations for both marginal and joint calibration. Evaluating the resulting statistics at the observed estimates gives
$R_j^{*(a)}=\operatorname{sign}(\hat\beta_j^{*(a)}-\hat\beta_j)
\sqrt{T_{m,j}^{*(a)}(\hat\beta_j)}$ and
$T_{m,\bm L}^{*(a)}(\hat{\bm v})$, $a=1,\ldots,B$.
Let $\hat q^R_{j,u}$ be the empirical $u$-quantile of the
bootstrap signed roots and $\hat c_{\bm L,1-\alpha}$ the
empirical $(1-\alpha)$-quantile of the bootstrap joint
statistics. Inverting the signed-root test with its two quantiles and the joint test with its upper quantile gives
\begin{align}
\mathcal I_{j,\mathrm{EL}}
 &=\left\{v:\hat q^R_{j,\alpha/2}\leq R_j(v)
                  \leq\hat q^R_{j,1-\alpha/2}\right\},
 \label{eq:implemented-el-interval}\\
\mathcal C^{\rm obs}_{1-\alpha}(\bm L)
 &=\left\{\bm v:T_{m,\bm L}(\bm v)\leq
                    \hat c_{\bm L,1-\alpha}\right\}.
 \label{eq:obs-region}
\end{align}

The profile Wilks limit concerns the worker-level statistic.
The following result establishes coverage for the intervals and
regions computed from the projected record-level statistics and
their bootstrap critical values.

\begin{thm}\label{thm:obs-el-calibrated}
Suppose the conditions of Theorem~\ref{add:th-estimation} hold,
and fix $\alpha\in(0,1)$. For a prespecified active index
$j\in\mathcal A^*$, the marginal interval in
\eqref{eq:implemented-el-interval} satisfies
$
\mathbb P\{\beta_j^*\in\mathcal I_{j,\mathrm{EL}}\}\to1-\alpha
\text{as } n,B\to\infty.
$
For joint inference, consider the prespecified contrast
$\bm v_0=\bm C_N\bm\beta^*
=\bm C_{N,\mathcal A^*}\bm\beta^*_{\mathcal A^*}$, where
$\bm C_{N,\mathcal A^*}$ is fixed and has full row rank $q$. Then the joint region in \eqref{eq:obs-region} satisfies
$
\mathbb P\{\bm v_0\in\mathcal C^{\rm obs}_{1-\alpha}(\bm L)\}
\to1-\alpha
\text{as } n,B\to\infty.
$
\end{thm}

\begin{remark}
Under the conditions of Theorem~\ref{thm:obs-el-calibrated},
as $n,B\to\infty$, the bootstrap-calibrated interval in
\eqref{eq:implemented-el-interval} covers the prespecified active
coefficient $\beta_j^*$ with probability tending to $1-\alpha$.
The joint region in \eqref{eq:obs-region} covers the entire
prespecified contrast vector $\bm v_0$ with probability tending
to the same nominal level.
\end{remark}

\begin{figure}[htb]
    \centering
    \includegraphics[width=\linewidth]{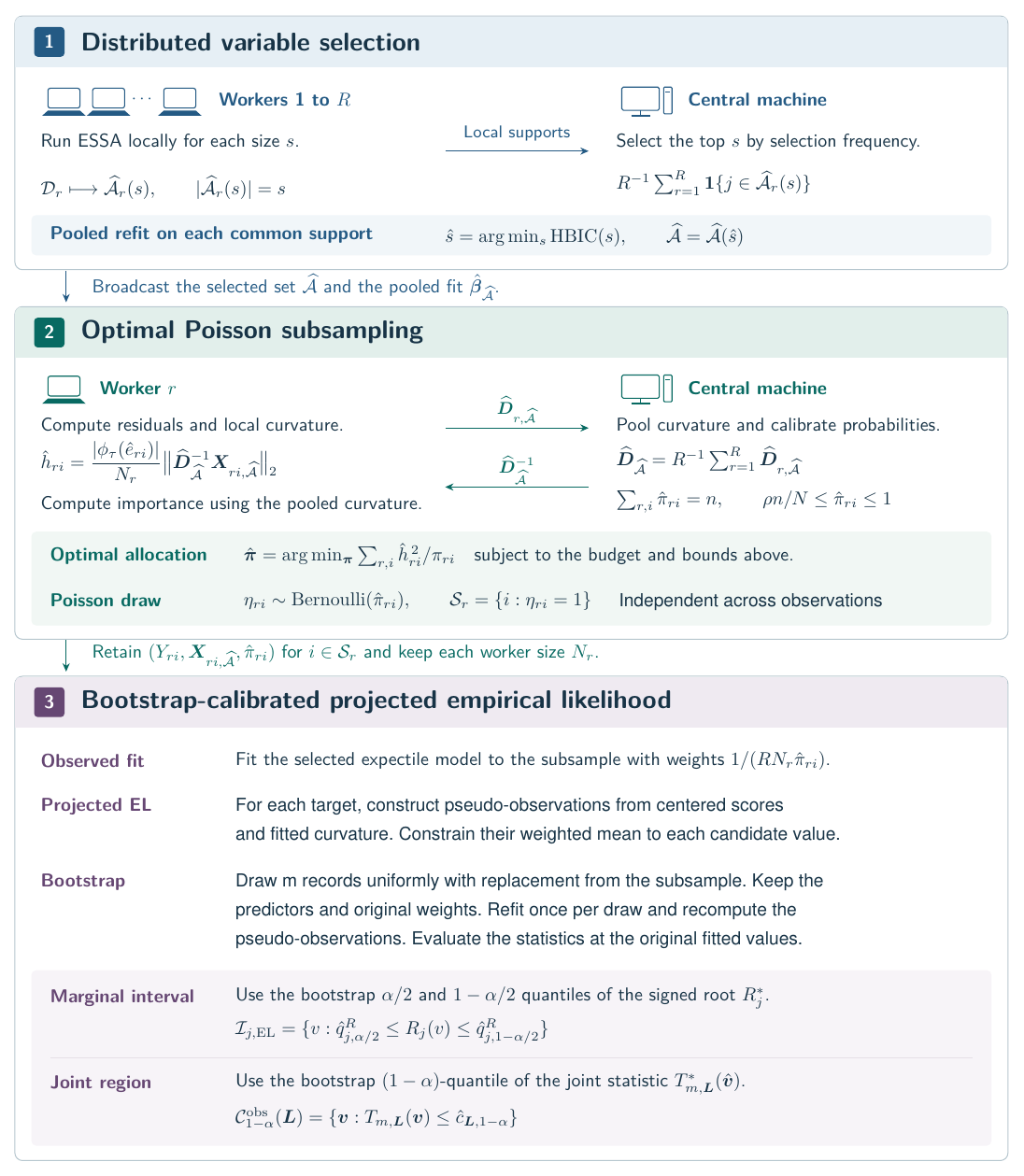}
\caption{Distributed expectile regression workflow with variable selection,
optimal Poisson subsampling, and bootstrap-calibrated projected
empirical likelihood inference.}
    \label{fig:distributed-expectile-framework}
\end{figure}

Figure~\ref{fig:distributed-expectile-framework} shows how the
confidence sets in Theorem~\ref{thm:obs-el-calibrated} are obtained.
Distributed variable selection identifies the active set, and
refitting the selected model to the full data determines the
Poisson inclusion probabilities. A single weighted fit to the
retained observations provides the scores and curvature needed
to evaluate the projected EL statistics at all candidate values.
Each bootstrap sample is refitted once, and the same refits
calibrate both the marginal intervals in
\eqref{eq:implemented-el-interval} and the joint regions in
\eqref{eq:obs-region}.

\section{Simulation study}\label{sec:simulation}

We use two examples to assess variable selection, coefficient estimation,
and confidence sets in distributed expectile regression. Worker sample
sizes vary in both examples. Within each setting of Example~1, workers
share the same covariate and error distributions, whereas these
distributions also vary across workers in Example~2. In both examples,
we distribute $N=10^5$ observations with $p=1000$ predictors across
$R=200$ workers. For $r=1,\ldots,100$, we draw $N_r$ independently and
uniformly from $\{300,\ldots,700\}$ and set $N_{r+100}=1000-N_r$.
For each expectile level $\tau\in\{0.1,0.5,0.9\}$, we generate
responses from model~\eqref{model} with
$\bm\beta^*=(1,1,1,1,1,0,\ldots,0)^{\T}$, so the true active set is
$\mathcal A^*=\{1,\ldots,5\}$. The covariate and error distributions are specified separately 
for Examples~1 and~2 below. We run $M=500$
independent replications for each simulation setting.

In each replication, we select the model by HBIC in \eqref{eq5_A-full}
and use the full-data fit on the selected model to compute the Poisson
inclusion probabilities in \eqref{eq:stableprob}. The expected
subsample size is $n=500$, and the minimum inclusion probability is
$\rho n/N=0.0025$, with $\rho=0.5$. Using the $m$ retained observations,
we minimize \eqref{eq:el-weighted-loss} to obtain
$\hat{\bm\beta}=\hat{\bm\beta}^{\rm EL}_{\hat{\mathcal A}}$.
The projected empirical likelihood (EL), bootstrap (Boot), and Wald
methods use the same selected model, subsample, and estimate. EL and
Boot also share the $B=500$ bootstrap refits described in
Section~\ref{sec:el}.

For replication $t=1,\ldots,M$, write $\hat{\mathcal A}^{(t)}$ for
the selected set and $\mathcal I^*=\{1,\ldots,p\}\setminus\mathcal A^*$
for the true inactive set. The numbers of selected active and inactive
predictors are $\mathrm{TP}_t=|\hat{\mathcal A}^{(t)}\cap\mathcal A^*|$
and $\mathrm{FP}_t=|\hat{\mathcal A}^{(t)}\cap\mathcal I^*|$,
respectively. The numbers of omitted active and inactive predictors are
$\mathrm{FN}_t=5-\mathrm{TP}_t$ and $\mathrm{TN}_t=995-\mathrm{FP}_t$.
We summarize selection by the true positive rate, false positive rate,
and selected model size,
$
\mathrm{TPR}_t=\frac{\mathrm{TP}_t}{\mathrm{TP}_t+\mathrm{FN}_t}
              =\frac{\mathrm{TP}_t}{5},
\mathrm{FPR}_t=\frac{\mathrm{FP}_t}{\mathrm{FP}_t+\mathrm{TN}_t}
              =\frac{\mathrm{FP}_t}{995},
\mathrm{Size}_t=|\hat{\mathcal A}^{(t)}|.
$
The exact support recovery rate is
$\mathrm{ESR}=M^{-1}\sum_{t=1}^M
\mathbb I\{\hat{\mathcal A}^{(t)}=\mathcal A^*\}$.
To assess estimation, we set unselected coefficients to zero in each
replication and compute the $\ell_1$ error
$\sum_{j=1}^p|\hat\beta_j-\beta_j^*|$ and the $\ell_2$ error
$\{\sum_{j=1}^p(\hat\beta_j-\beta_j^*)^2\}^{1/2}$.
We report the mean of each error across replications, with its sample
standard deviation in parentheses.

At the nominal $95\%$ level, EL uses the signed-root interval in
\eqref{eq:implemented-el-interval} for marginal inference and the
projected EL region in \eqref{eq:obs-region} for joint inference,
with $\alpha=0.05$ in both cases. Boot and Wald use a common covariance
estimate based on the coefficient-level pseudo-observations. Taking $\bm L$ to be the identity matrix on the selected model
gives pseudo-observations for the full vector of selected
coefficients. Let $\hat{\bm c}_k$ be the contribution of retained
record $k$ to the average score evaluated at the weighted subsample
estimate $\hat{\bm\beta}$, so that $\sum_{k=1}^m\hat{\bm c}_k$ is the
average score. Let $\hat{\bm D}$ be the working curvature at the
same estimate, and define$
\bar{\bm c}=\frac{1}{m}\sum_{k=1}^m\hat{\bm c}_k,
\bm Y_k=\hat{\bm\beta}
  +m\hat{\bm D}^{-1}(\hat{\bm c}_k-\bar{\bm c}),
 k=1,\ldots,m.
$
Multiplying the centered score contribution by $\hat{\bm D}^{-1}$
converts it to a first-order contribution on the coefficient scale.
The factor $m$ offsets the factor $1/m$ when averaging the
pseudo-observations. In particular,
$
\bar{\bm Y}
=\frac{1}{m}\sum_{k=1}^m\bm Y_k
=\hat{\bm\beta}
 +\hat{\bm D}^{-1}
   \left(\sum_{k=1}^m\hat{\bm c}_k-m\bar{\bm c}\right)
=\hat{\bm\beta},
$
where the last equality follows from the definition of
$\bar{\bm c}$.
For $m>1$, we estimate the covariance of $\bar{\bm Y}$ by dividing
the sample covariance matrix of the pseudo-observations by $m$.
Since $\bar{\bm Y}=\hat{\bm\beta}$, this gives
$
\hat{\bm S}_\beta
=\frac{1}{m}
 \left\{\frac{1}{m-1}\sum_{k=1}^m\bm Z_k\bm Z_k^\T\right\},
\bm Z_k=\bm Y_k-\hat{\bm\beta}.
$
Here $1/(m-1)$ is the sample covariance normalization, and the
additional factor $1/m$ gives the covariance estimator on the
scale of the sample mean. The resulting standard error for the
$j$th selected coefficient is
$
\widehat{\mathrm{se}}_j
=\sqrt{(\hat{\bm S}_\beta)_{jj}}.
$ For bootstrap draw
$a$, we apply the same construction to that draw's coefficient
estimate, working curvature, and score contributions to obtain
$\hat{\bm S}_\beta^{*(a)}$ and $\widehat{\mathrm{se}}_j^{*(a)}$.

For marginal inference, Boot and Wald use the same observed estimate
and standard error. Boot calibrates the two endpoints using the
empirical $u$-quantile $\hat q^t_{j,u}$ of the studentized statistics
$(\hat\beta_j^{*(a)}-\hat\beta_j)/\widehat{\mathrm{se}}_j^{*(a)}$,
$a=1,\ldots,B$. Wald uses the standard normal quantile $z_{0.975}$.
The resulting $95\%$ intervals are
\[
\begin{aligned}
\mathcal I_{j,\mathrm{Boot}}
 &=\bigl[
 \hat\beta_j-\hat q^t_{j,0.975}\widehat{\mathrm{se}}_j,\,
 \hat\beta_j-\hat q^t_{j,0.025}\widehat{\mathrm{se}}_j
 \bigr],\\
\mathcal I_{j,\mathrm{Wald}}
 &=\bigl[
 \hat\beta_j-z_{0.975}\widehat{\mathrm{se}}_j,\,
 \hat\beta_j+z_{0.975}\widehat{\mathrm{se}}_j
 \bigr],
\end{aligned}
\]
where $z_{0.975}$ is the $0.975$ quantile of the standard normal
distribution.

For joint inference, when all five active predictors are selected,
we take $\bm L$ to extract their coefficients from the selected
model. Thus the rows of $\bm L$ select the five active coefficients
in a fixed order, and $\hat{\bm v}=\bm L\hat{\bm\beta}$ is their
estimated vector. Applying the same linear transformation to the
covariance estimate $\hat{\bm S}_\beta$ gives
$\hat{\bm S}_L=\bm L\hat{\bm S}_\beta\bm L^\T$. This matrix contains
the estimated variances and pairwise covariances of the five
coefficient estimates.
For a candidate vector $\bm v$, the difference
$\hat{\bm v}-\bm v$ measures the estimation error under the
hypothesis that $\bm v$ is the true coefficient vector. Boot and
Wald use the same quadratic statistic,
$
Q(\bm v)
 =(\hat{\bm v}-\bm v)^\T
   \hat{\bm S}_L^{-1}(\hat{\bm v}-\bm v)$ where $ \hat{\bm S}_L=\bm L\hat{\bm S}_\beta\bm L^\T.
$
The inverse covariance matrix scales the difference by the
estimated uncertainty and accounts for correlation among the
five coefficient estimates. Under the joint normal approximation,
the covariance-standardized difference at the true coefficient
vector is approximately standard normal in five dimensions.
Wald therefore uses the $0.95$ quantile of the $\chi^2_5$
distribution, denoted by $\chi^2_{5,0.95}$.
Boot estimates the reference distribution from the bootstrap draws.
For draw $a$, we apply the same matrix $\bm L$ to the bootstrap
estimate $\hat{\bm\beta}^{*(a)}$ and center the resulting vector at
the observed estimate $\hat{\bm v}$. The difference
$\bm L\hat{\bm\beta}^{*(a)}-\hat{\bm v}$ is the bootstrap counterpart
of the estimation error in $Q(\bm v)$. We estimate its covariance
by applying $\bm L$ to the coefficient covariance estimate
$\hat{\bm S}_\beta^{*(a)}$ computed from the same draw. This gives,
for $a=1,\ldots,B$,
\[
Q^{*(a)}(\hat{\bm v})
 =(\bm L\hat{\bm\beta}^{*(a)}-\hat{\bm v})^\T
   \bigl(\bm L\hat{\bm S}_\beta^{*(a)}\bm L^\T\bigr)^{-1}
   (\bm L\hat{\bm\beta}^{*(a)}-\hat{\bm v}).
\]
The bootstrap critical value $\hat c_{\mathrm{Boot},0.95}$ is the
empirical $0.95$ quantile of
$\{Q^{*(a)}(\hat{\bm v}):a=1,\ldots,B\}$.
For each method, the $95\%$ joint confidence region consists of
all candidate vectors $\bm v$ for which the observed statistic
$Q(\bm v)$ does not exceed that method's critical value. Inverting
the two tests gives
\begin{equation}\label{eq:simulation-joint-regions}
\mathcal C_{\mathrm{Boot}}
 =\{\bm v:Q(\bm v)\leq\hat c_{\mathrm{Boot},0.95}\},
\qquad
\mathcal C_{\mathrm{Wald}}
 =\{\bm v:Q(\bm v)\leq\chi^2_{5,0.95}\}.
\end{equation}

For method $H\in\{\mathrm{EL},\mathrm{Boot},\mathrm{Wald}\}$,
write $\mathcal I_{j,H}^{(t)}=[L_{j,H}^{(t)},U_{j,H}^{(t)}]$
for the marginal interval for active coefficient $j$ and
$\mathcal C_H^{(t)}$ for the joint region for the five active
coefficients in replication $t$. All five active predictors were
retained and all marginal intervals were finite in every replication.
With $\bm v_0=(1,1,1,1,1)^\T$, we assess marginal coverage by whether
the interval contains the true coefficient and joint coverage by
whether the region contains the full true vector. When the joint
regions are available in every replication, both coverage rates are
computed over the same $M$ replications:
\begin{equation}\label{eq:joint-cp}
\widehat{\mathrm{CP}}_{j,H}
 =\frac{1}{M}\sum_{t=1}^M
   \mathbb I\{\beta_j^*\in\mathcal I_{j,H}^{(t)}\},
\qquad
\widehat{\mathrm{CP}}^{\rm joint}_H
 =\frac{1}{M}\sum_{t=1}^M
   \mathbb I\{\bm v_0\in\mathcal C_H^{(t)}\}.
\end{equation}
We summarize marginal interval length by
$
\mathrm{AIL}_{j,H}
 =\frac{1}{M}\sum_{t=1}^M
   \bigl(U_{j,H}^{(t)}-L_{j,H}^{(t)}\bigr).
$

\noindent\textbf{Example 1.} We draw the predictor vectors independently
from $N_p(\bm 0,\bm\Upsilon)$, with $\Upsilon_{jk}=0.5^{|j-k|}$.
At each $\tau\in \{0.1,0.5,0.9\}$, we consider four error distributions in separate settings.
Within each setting, all workers draw the $Z_{ri}$
independently from the same distribution, independently of the
predictors.
In Case~(a), $Z_{ri}\sim N(0,1)$. In Case~(b), $Z_{ri}$ follows
Student's $t$ distribution with three degrees of freedom. In Case~(c),
$Z_{ri}$ follows a Weibull distribution with shape $1.75$ and scale $1$.
In Case~(d), $Z_{ri}$ follows the normal mixture
$0.5N(-2,1)+0.5N(2,2)$. In each case, we draw $Z_{ri}$
independently of $\bm X_{ri}$. Let $e_\tau$ be the population
$\tau$-expectile of the chosen distribution, so that
$\mathbb E\{\phi_\tau(Z_{ri}-e_\tau)\}=0$. By independence,
$Z_{ri}-e_\tau$ has zero conditional $\tau$-expectile given
$\bm X_{ri}$.
To make the conditional error variance depend on the first predictor,
we set $\epsilon_{ri}=\sigma_{ri}(Z_{ri}-e_\tau)$, where
$\sigma_{ri}=\exp\{0.75\tanh(X_{ri,1})\}/C_{0.75}$ and
$C_{0.75}=[\mathbb E\{\exp(1.5\tanh(G))\}]^{1/2}$ for
$G\sim N(0,1)$. Since $X_{ri,1}\sim N(0,1)$, this normalization
gives $\mathbb E(\sigma_{ri}^2)=1$. Given $\bm X_{ri}$,
$\sigma_{ri}$ is a fixed positive scale factor, so scaling
$Z_{ri}-e_\tau$ by $\sigma_{ri}$ preserves its zero conditional
$\tau$-expectile. Thus the conditional $\tau$-expectile of
$\epsilon_{ri}$ is zero, and that of $Y_{ri}$ is
$\bm X_{ri}^{\T}\bm\beta^*$.

\noindent\textbf{Example 2.} We retain the worker sample sizes $N_r$ and the coefficient vector
$\bm\beta^*$ from Example~1 and allow both the predictor and error
distributions to vary across the $R=200$ workers. In each replication,
we generate a separate dataset for each $\tau\in\{0.1,0.5,0.9\}$.
For worker $r$, let $t_r=(r-1)/(R-1)$, $a_r=d_r=0.8+0.4t_r$, and
$c_r=0.2+0.4t_r$, where $a_r$ and $d_r$ control the scales of the
predictors and errors, respectively. For each $i=1,\ldots,N_r$,
we draw $\bm G_{ri}\sim N_p(\bm 0,\bm\Sigma_r)$ independently across
observations and workers, with $(\Sigma_r)_{jk}=c_r^{|j-k|}$, and
set $\bm X_{ri}=a_r\bm G_{ri}$. Since $(\bm\Sigma_r)_{jj}=1$ and
$(\bm\Sigma_r)_{j,j+1}=c_r$, each predictor on worker $r$ has
standard deviation $a_r$, and adjacent predictors have correlation
$c_r$. As $t_r$ increases from $0$ to $1$ across workers, $a_r$
increases from $0.8$ to $1.2$ and $c_r$ increases from $0.2$ to $0.6$.

We divide the workers into four groups of 50 and assign the
distribution of $Z_{ri}$ by group as follows:
\[
\begin{array}{ccl}
\text{Group} & \text{Worker indices} & \text{Distribution of } Z_{ri}\\
1 & 1,5,9,\ldots,197  & F_1=N(0,1)\\
2 & 2,6,10,\ldots,198 & F_2=0.5N(-2,1)+0.5N(2,2)\\
3 & 3,7,11,\ldots,199 & F_3=\operatorname{Weibull}(2,1)\\
4 & 4,8,12,\ldots,200 & F_4=0.8N(-1,1)+0.2N(4,1).
\end{array}
\]
Let $g_r$ denote the group of worker $r$. We draw
$Z_{ri}\sim F_{g_r}$ independently across observations and
independently of the predictors. For each $g$ and $\tau$, we compute
the population $\tau$-expectile $e_{g,\tau}$ of $F_g$ by numerical
integration and root finding. We then set
$
\sigma_{ri}=d_r\frac{\exp\{0.75\tanh(X_{ri,1}/a_r)\}}{C_{0.75}},
\epsilon_{ri}=\sigma_{ri}(Z_{ri}-e_{g_r,\tau}),
Y_{ri}=\bm X_{ri}^{\T}\bm\beta^*+\epsilon_{ri}.$
Since $X_{ri,1}/a_r\sim N(0,1)$, the normalization $C_{0.75}$ from
Example~1 gives $\mathbb E(\sigma_{ri}^2)=d_r^2$.
By the definition of $e_{g_r,\tau}$ and the independence of $Z_{ri}$
and $\bm X_{ri}$, the conditional $\tau$-expectile of
$Z_{ri}-e_{g_r,\tau}$ given $\bm X_{ri}$ is zero on worker $r$.
Given $\bm X_{ri}$, $\sigma_{ri}$ is a fixed positive scale factor,
so multiplying by $\sigma_{ri}$ preserves this zero conditional
$\tau$-expectile. Since $\epsilon_{ri}$ has zero conditional $\tau$-expectile, the
$\tau$-expectile of $Y_{ri}$ given $\bm X_{ri}$ is
$\bm X_{ri}^{\T}\bm\beta^*$ on every worker.

Tables~\ref{tab:selection-estimation}
and~\ref{tab:component-coverage-length} summarize the results for
Example~1. All five active predictors were retained in every
replication, and the exact support recovery rate was at least
$97.4\%$. Case~(c) had the smallest mean $\ell_1$ and $\ell_2$
estimation errors at each expectile level. EL marginal coverage,
averaged over the five active coefficients, ranged from $93.9\%$
to $95.4\%$, and its intervals were generally shorter than those
of Boot and Wald. Joint coverage ranged from $94.0\%$ to $96.6\%$
for both EL and Boot and from $92.8\%$ to $95.6\%$ for Wald.

Tables~\ref{tab:selection-estimation-het}
and~\ref{tab:component-coverage-length-het} show that, in Example~2,
exact support recovery was at least $99.8\%$ across the three
expectile levels and that both mean estimation errors increased
with $\tau$. EL marginal coverage averaged over the five active
coefficients was $94.4\%$, $94.5\%$, and $95.1\%$ at $\tau=0.1$,
$0.5$, and $0.9$, respectively, with shorter intervals on average.
Joint coverage was below $94\%$ for all three methods at $\tau=0.5$.
At $\tau=0.9$, joint coverage was $95.6\%$ for EL, $95.2\%$ for Boot,
and $93.2\%$ for Wald.

\begin{table}[!htb]
\centering
\caption{Variable selection and coefficient estimation accuracy in Example~1
over 500 replications for each error distribution and expectile level.
The $\ell_1$ and $\ell_2$ errors are reported as means with standard
deviations in parentheses. }
\label{tab:selection-estimation}
\small
\setlength{\tabcolsep}{3pt}
\resizebox{\linewidth}{!}{%
\begin{tabular}{@{}c*{6}{c}@{\hspace{1.5em}}*{6}{c}@{}}
\toprule
& \multicolumn{6}{c}{Case (a)}
& \multicolumn{6}{c}{Case (b)} \\
\cmidrule(lr){2-7}\cmidrule(lr){8-13}
$\tau$
& TPR & FPR & ESR & Size & $\ell_1$ error & $\ell_2$ error
& TPR & FPR & ESR & Size & $\ell_1$ error & $\ell_2$ error \\
\midrule
0.1
& 1.00 & 0.000 & 1.000 & 5.000 & 0.1547 (0.0598) & 0.0821 (0.0303)
& 1.00 & 0.000 & 0.974 & 5.036
& 0.2894 (0.1113) & 0.1522 (0.0555) \\
0.5
& 1.00 & 0.000 & 1.000 & 5.000 & 0.1576 (0.0602) & 0.0834 (0.0303)
& 1.00 & 0.000 & 1.000 & 5.000 & 0.2220 (0.0896) & 0.1175 (0.0455) \\
0.9
& 1.00 & 0.000 & 0.996 & 5.004
& 0.1552 (0.0600) & 0.0819 (0.0305)
& 1.00 & 0.000 & 0.978 & 5.036
& 0.2929 (0.1093) & 0.1551 (0.0557) \\
\midrule
& \multicolumn{6}{c}{Case (c)}
& \multicolumn{6}{c}{Case (d)} \\
\cmidrule(lr){2-7}\cmidrule(lr){8-13}
$\tau$
& TPR & FPR & ESR & Size & $\ell_1$ error & $\ell_2$ error
& TPR & FPR & ESR & Size & $\ell_1$ error & $\ell_2$ error \\
\midrule
0.1
& 1.00 & 0.000 & 1.000 & 5.000 & 0.0603 (0.0233) & 0.0319 (0.0119)
& 1.00 & 0.000 & 1.000 & 5.000 & 0.2769 (0.1117) & 0.1461 (0.0565) \\
0.5
& 1.00 & 0.000 & 1.000 & 5.000 & 0.0861 (0.0335) & 0.0452 (0.0171)
& 1.00 & 0.000 & 1.000 & 5.000 & 0.4228 (0.1567) & 0.2212 (0.0771) \\
0.9
& 1.00 & 0.000 & 0.990 & 5.010
& 0.1017 (0.0394) & 0.0537 (0.0202)
& 1.00 & 0.000 & 1.000 & 5.000 & 0.3442 (0.1237) & 0.1816 (0.0628) \\
\bottomrule
\end{tabular}%
}
\end{table}

\begin{table}[!htb]
\centering
\caption{Coverage of nominal $95\%$ confidence sets in Example~1 over 500 replications.
Coefficient rows report average marginal coverage, with the average length of the corresponding confidence interval given in parentheses.
Joint rows report coverage for all five active coefficients.}
\label{tab:component-coverage-length}
\small
\setlength{\tabcolsep}{4pt}
\resizebox{\linewidth}{!}{%
\begin{tabular}{@{}cc*{3}{c}@{\hspace{1.5em}}*{3}{c}@{}}
\toprule
& & \multicolumn{3}{c}{Case (a)} & \multicolumn{3}{c}{Case (b)} \\
\cmidrule(lr){3-5}\cmidrule(lr){6-8}
$\tau$ & Coefficient & EL & Boot & Wald & EL & Boot & Wald \\
\midrule
0.1 & $\beta_1$
& 0.930 (0.1467) & 0.934 (0.1484) & 0.942 (0.1490)
& 0.960 (0.2781) & 0.968 (0.2810) & 0.970 (0.2780) \\
& $\beta_2$
& 0.936 (0.1560) & 0.940 (0.1579) & 0.942 (0.1577)
& 0.950 (0.2915) & 0.950 (0.2949) & 0.950 (0.2935) \\
& $\beta_3$
& 0.946 (0.1571) & 0.950 (0.1590) & 0.954 (0.1587)
& 0.956 (0.2919) & 0.956 (0.2950) & 0.962 (0.2936) \\
& $\beta_4$
& 0.940 (0.1561) & 0.944 (0.1579) & 0.950 (0.1586)
& 0.936 (0.2917) & 0.938 (0.2950) & 0.944 (0.2931) \\
& $\beta_5$
& 0.944 (0.1413) & 0.950 (0.1430) & 0.952 (0.1435)
& 0.950 (0.2647) & 0.956 (0.2677) & 0.950 (0.2667) \\
& Joint & 0.966 & 0.966 & 0.956 & 0.958 & 0.962 & 0.948 \\
\addlinespace[2pt]
0.5 & $\beta_1$
& 0.948 (0.1518) & 0.952 (0.1530) & 0.956 (0.1535)
& 0.930 (0.2137) & 0.930 (0.2153) & 0.926 (0.2160) \\
& $\beta_2$
& 0.936 (0.1603) & 0.938 (0.1617) & 0.938 (0.1620)
& 0.946 (0.2260) & 0.950 (0.2278) & 0.954 (0.2295) \\
& $\beta_3$
& 0.956 (0.1614) & 0.956 (0.1628) & 0.960 (0.1627)
& 0.948 (0.2262) & 0.948 (0.2280) & 0.954 (0.2288) \\
& $\beta_4$
& 0.962 (0.1604) & 0.964 (0.1618) & 0.968 (0.1624)
& 0.948 (0.2260) & 0.950 (0.2278) & 0.952 (0.2288) \\
& $\beta_5$
& 0.968 (0.1469) & 0.968 (0.1482) & 0.962 (0.1487)
& 0.948 (0.2069) & 0.952 (0.2086) & 0.956 (0.2092) \\
& Joint & 0.944 & 0.940 & 0.944 & 0.940 & 0.944 & 0.942 \\
\addlinespace[2pt]
0.9 & $\beta_1$
& 0.944 (0.1474) & 0.950 (0.1491) & 0.946 (0.1489)
& 0.926 (0.2778) & 0.928 (0.2809) & 0.930 (0.2772) \\
& $\beta_2$
& 0.950 (0.1551) & 0.952 (0.1569) & 0.956 (0.1575)
& 0.942 (0.2931) & 0.944 (0.2963) & 0.946 (0.2951) \\
& $\beta_3$
& 0.952 (0.1557) & 0.956 (0.1575) & 0.950 (0.1577)
& 0.942 (0.2913) & 0.950 (0.2946) & 0.942 (0.2935) \\
& $\beta_4$
& 0.946 (0.1549) & 0.952 (0.1567) & 0.948 (0.1574)
& 0.944 (0.2913) & 0.946 (0.2946) & 0.950 (0.2938) \\
& $\beta_5$
& 0.952 (0.1429) & 0.958 (0.1446) & 0.956 (0.1448)
& 0.948 (0.2662) & 0.952 (0.2693) & 0.950 (0.2681) \\
& Joint & 0.958 & 0.952 & 0.936 & 0.952 & 0.948 & 0.934 \\
\midrule
& & \multicolumn{3}{c}{Case (c)} & \multicolumn{3}{c}{Case (d)} \\
\cmidrule(lr){3-5}\cmidrule(lr){6-8}
$\tau$ & Coefficient & EL & Boot & Wald & EL & Boot & Wald \\
\midrule
0.1 & $\beta_1$
& 0.948 (0.0566) & 0.950 (0.0573) & 0.952 (0.0578)
& 0.948 (0.2552) & 0.948 (0.2580) & 0.952 (0.2611) \\
& $\beta_2$
& 0.942 (0.0603) & 0.946 (0.0610) & 0.950 (0.0613)
& 0.950 (0.2695) & 0.954 (0.2726) & 0.958 (0.2756) \\
& $\beta_3$
& 0.956 (0.0600) & 0.960 (0.0607) & 0.960 (0.0610)
& 0.950 (0.2706) & 0.950 (0.2737) & 0.950 (0.2757) \\
& $\beta_4$
& 0.948 (0.0603) & 0.948 (0.0610) & 0.956 (0.0612)
& 0.934 (0.2689) & 0.936 (0.2721) & 0.936 (0.2753) \\
& $\beta_5$
& 0.932 (0.0551) & 0.934 (0.0557) & 0.948 (0.0559)
& 0.926 (0.2443) & 0.928 (0.2472) & 0.934 (0.2499) \\
& Joint & 0.960 & 0.960 & 0.952 & 0.946 & 0.952 & 0.948 \\
\addlinespace[2pt]
0.5 & $\beta_1$
& 0.944 (0.0800) & 0.944 (0.0806) & 0.942 (0.0809)
& 0.952 (0.3860) & 0.954 (0.3894) & 0.954 (0.3894) \\
& $\beta_2$
& 0.928 (0.0846) & 0.934 (0.0853) & 0.934 (0.0855)
& 0.950 (0.4075) & 0.950 (0.4114) & 0.950 (0.4109) \\
& $\beta_3$
& 0.952 (0.0850) & 0.954 (0.0858) & 0.954 (0.0859)
& 0.948 (0.4099) & 0.952 (0.4138) & 0.950 (0.4126) \\
& $\beta_4$
& 0.964 (0.0847) & 0.966 (0.0855) & 0.968 (0.0855)
& 0.940 (0.4093) & 0.942 (0.4131) & 0.942 (0.4141) \\
& $\beta_5$
& 0.944 (0.0769) & 0.950 (0.0776) & 0.944 (0.0779)
& 0.946 (0.3738) & 0.952 (0.3775) & 0.952 (0.3770) \\
& Joint & 0.946 & 0.948 & 0.948 & 0.944 & 0.940 & 0.944 \\
\addlinespace[2pt]
0.9 & $\beta_1$
& 0.940 (0.0950) & 0.942 (0.0961) & 0.936 (0.0955)
& 0.948 (0.3134) & 0.950 (0.3169) & 0.960 (0.3197) \\
& $\beta_2$
& 0.918 (0.1001) & 0.922 (0.1013) & 0.920 (0.1012)
& 0.936 (0.3316) & 0.942 (0.3356) & 0.948 (0.3371) \\
& $\beta_3$
& 0.954 (0.1010) & 0.956 (0.1022) & 0.954 (0.1020)
& 0.948 (0.3338) & 0.952 (0.3377) & 0.952 (0.3388) \\
& $\beta_4$
& 0.946 (0.1006) & 0.948 (0.1018) & 0.954 (0.1013)
& 0.928 (0.3323) & 0.936 (0.3363) & 0.940 (0.3386) \\
& $\beta_5$
& 0.946 (0.0918) & 0.946 (0.0929) & 0.948 (0.0927)
& 0.942 (0.3017) & 0.948 (0.3054) & 0.950 (0.3073) \\
& Joint & 0.962 & 0.954 & 0.928 & 0.966 & 0.960 & 0.952 \\
\bottomrule
\end{tabular}%
}
\end{table}

\begin{table}[!htb]
\centering
\caption{Variable selection and coefficient estimation accuracy in Example~2 over 500 replications for each expectile level.
The $\ell_1$ and $\ell_2$ errors are reported as means with standard
deviations in parentheses. }
\label{tab:selection-estimation-het}
\small
\setlength{\tabcolsep}{4pt}
\begin{tabular}{@{}c*{6}{c}@{}}
\toprule
$\tau$
& TPR & FPR & ESR & Size & $\ell_1$ error & $\ell_2$ error \\
\midrule
0.1 & 1.00 & 0.000 & 1.000 & 5.000 & 0.1706 (0.0626) & 0.0907 (0.0315) \\
0.5 & 1.00 & 0.000 & 1.000 & 5.000 & 0.2416 (0.0874) & 0.1285 (0.0437) \\
0.9 & 1.00 & 0.000 & 0.998 & 5.002 & 0.2500 (0.0872) & 0.1321 (0.0441) \\
\bottomrule
\end{tabular}
\end{table}

\begin{table}[!htb]
\centering
\caption{Coverage of nominal $95\%$ confidence sets in Example~2 over 500 replications.
Coefficient rows report average marginal coverage, with the average length of the corresponding confidence interval given in parentheses.
Joint rows report coverage for all five active coefficients.}
\label{tab:component-coverage-length-het}
\small
\setlength{\tabcolsep}{4pt}
\begin{tabular}{@{}cc*{3}{c}@{}}
\toprule
$\tau$ & Coefficient & EL & Boot & Wald \\
\midrule
0.1 & $\beta_1$ & 0.956 (0.1664) & 0.958 (0.1681) & 0.956 (0.1684) \\
    & $\beta_2$ & 0.932 (0.1698) & 0.938 (0.1718) & 0.938 (0.1716) \\
    & $\beta_3$ & 0.954 (0.1683) & 0.956 (0.1702) & 0.960 (0.1712) \\
    & $\beta_4$ & 0.946 (0.1675) & 0.946 (0.1695) & 0.960 (0.1703) \\
    & $\beta_5$ & 0.934 (0.1591) & 0.936 (0.1609) & 0.942 (0.1618) \\
    & Joint     & 0.948          & 0.950          & 0.946          \\
\addlinespace[2pt]
0.5 & $\beta_1$ & 0.944 (0.2323) & 0.946 (0.2340) & 0.952 (0.2344) \\
    & $\beta_2$ & 0.944 (0.2390) & 0.944 (0.2409) & 0.950 (0.2412) \\
    & $\beta_3$ & 0.930 (0.2380) & 0.930 (0.2400) & 0.944 (0.2404) \\
    & $\beta_4$ & 0.956 (0.2365) & 0.956 (0.2384) & 0.956 (0.2392) \\
    & $\beta_5$ & 0.950 (0.2239) & 0.950 (0.2258) & 0.954 (0.2267) \\
    & Joint     & 0.936          & 0.936          & 0.938          \\
\addlinespace[2pt]
0.9 & $\beta_1$ & 0.950 (0.2414) & 0.954 (0.2440) & 0.952 (0.2424) \\
    & $\beta_2$ & 0.946 (0.2478) & 0.948 (0.2507) & 0.950 (0.2492) \\
    & $\beta_3$ & 0.944 (0.2475) & 0.948 (0.2503) & 0.944 (0.2491) \\
    & $\beta_4$ & 0.956 (0.2456) & 0.962 (0.2484) & 0.958 (0.2474) \\
    & $\beta_5$ & 0.958 (0.2335) & 0.960 (0.2362) & 0.948 (0.2348) \\
    & Joint     & 0.956          & 0.952          & 0.932          \\
\bottomrule
\end{tabular}
\end{table}

\section{Superconductivity data}
\label{sec:superconductivity-application}

The superconductivity dataset comprises $N=21263$ complete records
compiled from Japan's SuperCon database and is available from the UCI
Machine Learning Repository \citep{HamidiehUCI2018} at
\url{https://archive.ics.uci.edu/dataset/464/superconductivty+data}.
The response is $\log(T_c)$, where the measured critical temperature
$T_c$ ranges from 0.00021 to 185~K, with a median of 20~K. The
original predictors comprise the number of distinct elements and 80
summaries of eight elemental properties: atomic mass, first ionization
energy, atomic radius, density, electron affinity, heat of fusion,
thermal conductivity, and valence. We exclude the unweighted range of
thermal conductivity because 10376 records (48.8\%) share the same
value. Of the $p=80$ retained predictors, we keep element count and
unweighted valence range on their original scales. Their coefficients
represent the change in the conditional expectile of $\log(T_c)$
associated with one additional element or a one-unit increase in
valence range, respectively, holding the other predictors fixed.
We standardize the remaining 78 predictors.

\begin{figure}[!htb]
\centering
\includegraphics[width=0.86\linewidth]{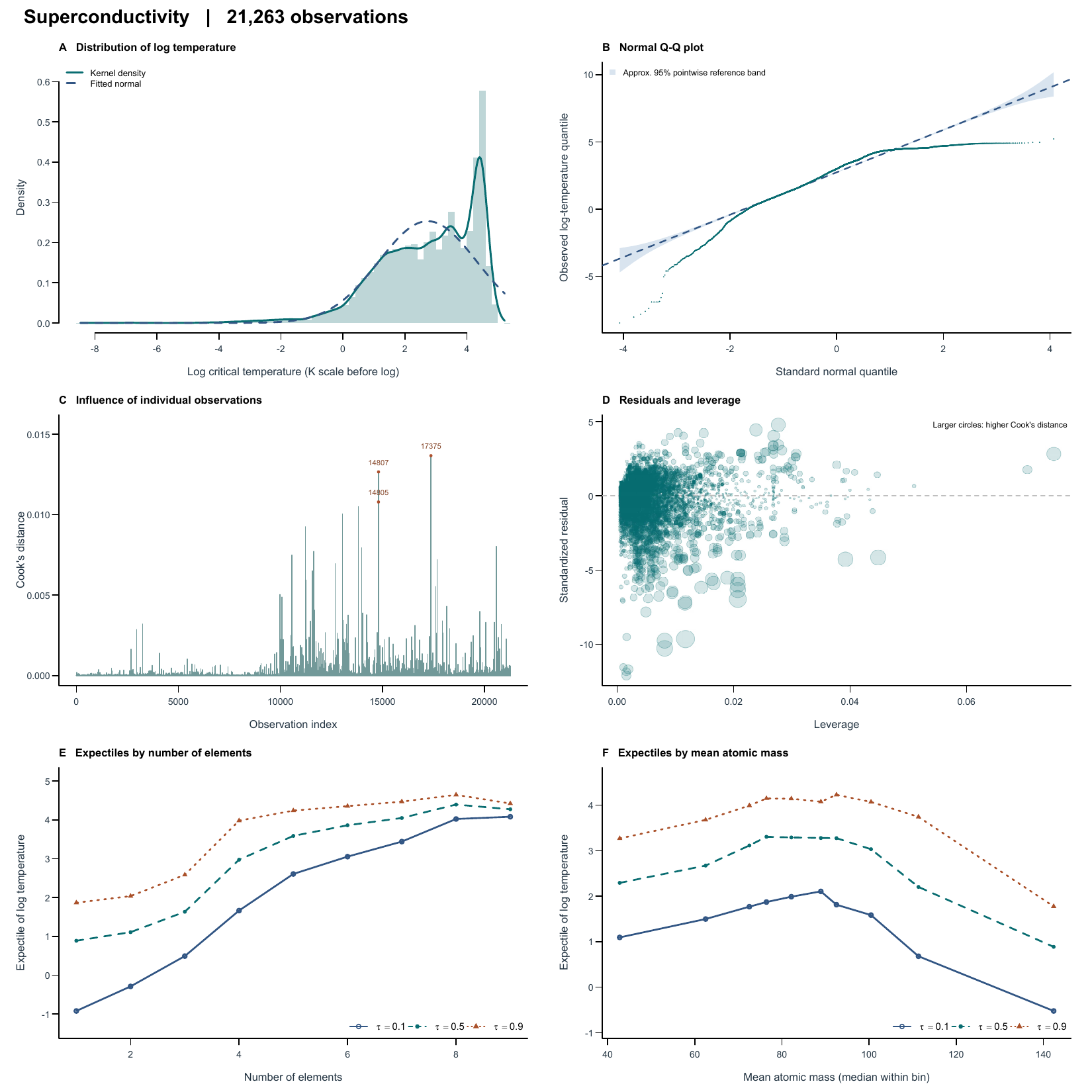}
\caption{Log critical temperature and composition. (A--B) Histogram and
normal Q--Q plot. (C--D) Cook's distance and standardized residuals
versus leverage for the least-squares fit. Larger circles indicate
greater influence. (E--F) Empirical expectiles by element count
and mean atomic mass.}
\label{fig:sc-features}
\end{figure}

Figure~\ref{fig:sc-features} shows how the observed temperatures
vary across records and composition groups. The distribution of
$\log(T_c)$ has a long left tail and a pronounced peak toward its
upper end (panels A and B). The least-squares diagnostics identify
several influential records, as well as observations with large
negative residuals despite ordinary leverage (panels C and D).
Composition is associated with both the level and the spread of
log temperatures. The gap between the empirical expectiles at
$\tau=0.1$ and $\tau=0.9$ narrows as the number of distinct elements
increases from two to six (panel E). Across deciles of mean atomic
mass, all three plotted expectiles peak near the middle and decline
in the heaviest groups (panel F). These patterns motivate comparing
the lower expectile, conditional mean, and upper expectile at
$\tau=0.1,0.5,0.9$ after adjustment for the other selected
composition descriptors.

Of the 21263 records, 3952 (18.6\%) have a measured critical
temperature of at least 77~K, a threshold near the normal boiling
point of nitrogen. We use predicted critical temperatures to rank
materials for follow-up. If the model underestimates the critical
temperature of a material with measured $T_c\geq77$~K, the material
may rank too low to be included in the shortlist.
This screening objective motivates fitting upper expectile models
at $\tau=0.8$ and $\tau=0.9$ alongside the conditional mean model
at $\tau=0.5$. For prediction errors of equal magnitude on the
$\log(T_c)$ scale, the ratio of the loss for underprediction to
that for overprediction is $1{:}1$ at $\tau=0.5$, $4{:}1$ at
$\tau=0.8$, and $9{:}1$ at $\tau=0.9$. Including $\tau=0.8$ allows
us to examine whether the predictors selected at $\tau=0.9$ are
also selected when underprediction receives less weight. We also
compare the out-of-sample prediction errors of both upper expectile
models with those of the conditional mean model.

\subsection{Full-data variable selection and confidence intervals}
\label{subsec:sc-inference}

We identify descriptors associated with the conditional expectiles
of $\log(T_c)$ and quantify uncertainty in their coefficients.
At each expectile level, we apply the HBIC procedure in
Section~\ref{subsec:selection} to all 21263 records, selecting
13, 15, 19, and 18 predictors at $\tau=0.1,0.5,0.8,0.9$,
respectively. The restricted full-data fit determines the Poisson
inclusion probabilities as described in Section~\ref{subsec:subsampling},
with expected subsample size $n=500$ and minimum inclusion probability
$0.5n/N$. At each level, we hold the selected model and inclusion
probabilities fixed and draw 500 independent Poisson subsamples.
For each draw, projected empirical likelihood (EL), bootstrap (Boot),
and Wald construct nominal 95\% confidence intervals for the same
coefficients using a common inverse probability weighted fit
(Sections~\ref{sec:el} and~\ref{sec:simulation}). EL and Boot also
share $B=500$ bootstrap refits. This design lets us compare interval
lengths across methods and subsamples for a fixed model at each level.

Tables~\ref{tab:sc-poisson500-01}--\ref{tab:sc-poisson500-09}
report slope estimates, confidence interval endpoints, and interval
lengths. The abbreviations \textsf{wtd}, \textsf{gmean},
\textsf{std}, and \textsf{fie} denote atomic-fraction weighting,
geometric mean, standard deviation, and first ionization energy,
respectively. Four descriptors are selected at all four expectile
levels: \textsf{range\_fie}, \textsf{wtd\_mean\_atomic\_radius},
\textsf{wtd\_gmean\_FusionHeat}, and
\textsf{wtd\_std\_ThermalConductivity}. Their estimated slopes are
positive at every level, and the reported lower confidence limits
are positive for all three methods.
For \textsf{wtd\_std\_ThermalConductivity}, the estimated slopes are
0.7197, 0.9777, 0.4817, and 0.3346 at $\tau=0.1,0.5,0.8,0.9$,
respectively. Within each fitted model, greater variation in thermal
conductivity among constituent elements is associated with a higher
conditional expectile of $\log(T_c)$, holding the other selected
predictors fixed. The slope at $\tau=0.8$ lies between the estimates
at $\tau=0.5$ and $\tau=0.9$. Each slope is adjusted for the
predictors selected at its own expectile level.
Including $\tau=0.8$ lets us assess whether descriptors identified
at $\tau=0.9$ remain relevant when the fitting loss gives less weight
to underprediction. All four common descriptors are retained at
$\tau=0.8$, and their positive associations persist at this level.
For screening, the $\tau=0.8$ fit provides a way to rank materials
while giving underprediction more weight than the conditional mean
fit does. Its predictions can therefore be used to assess how a
moderate emphasis on underprediction affects which materials are
prioritized for follow-up at 77~K.
EL gives the shortest mean interval length across the selected
predictors at each expectile level. In increasing order of $\tau$,
the mean lengths are 0.5082, 0.5300, 0.8867, and 0.8180 for EL;
0.5159, 0.5377, 0.9013, and 0.8294 for Boot; and 0.5122, 0.5331,
0.9203, and 0.8262 for Wald. Across the 65 predictor--expectile
pairs, EL gives shorter reported intervals in 64 comparisons with
Boot and 40 comparisons with Wald.

\begin{table*}[!htb]
\centering
\caption{Coefficient estimates, 95\% confidence interval endpoints,
and interval lengths at $\tau=0.1$, each averaged over 500 Poisson
subsamples.}
\label{tab:sc-poisson500-01}
\small
\setlength{\tabcolsep}{3pt}
\renewcommand{\arraystretch}{1.18}
\resizebox{\linewidth}{!}{%
\begin{tabular}{@{}l*{10}{r}@{}}
\toprule
 & & \multicolumn{3}{c}{EL} & \multicolumn{3}{c}{Boot} & \multicolumn{3}{c}{Wald} \\
\cmidrule(lr){3-5}\cmidrule(lr){6-8}\cmidrule(l){9-11}
Selected predictor & Estimate & Lower & Upper & Length & Lower & Upper & Length & Lower & Upper & Length \\
\midrule
\textsf{range\_Valence}
  & $0.2590$ & $0.1312$ & $0.3836$ & $0.2524$ & $0.1285$ & $0.3861$ & $0.2576$ & $0.1335$ & $0.3845$ & $0.2509$ \\
\textsf{range\_fie}
  & $1.1699$ & $0.6140$ & $1.7338$ & $1.1198$ & $0.6076$ & $1.7404$ & $1.1328$ & $0.6018$ & $1.7380$ & $1.1363$ \\
\textsf{std\_fie}
  & $-0.8788$ & $-1.3857$ & $-0.3723$ & $1.0134$ & $-1.3914$ & $-0.3668$ & $1.0246$ & $-1.3919$ & $-0.3657$ & $1.0263$ \\
\textsf{mean\_atomic\_radius}
  & $-0.3218$ & $-0.4705$ & $-0.1739$ & $0.2966$ & $-0.4727$ & $-0.1718$ & $0.3009$ & $-0.4713$ & $-0.1723$ & $0.2990$ \\
\textsf{wtd\_mean\_atomic\_radius}
  & $0.4381$ & $0.2368$ & $0.6386$ & $0.4017$ & $0.2341$ & $0.6411$ & $0.4071$ & $0.2362$ & $0.6401$ & $0.4039$ \\
\textsf{wtd\_entropy\_atomic\_radius}
  & $1.2575$ & $0.8240$ & $1.6887$ & $0.8647$ & $0.8181$ & $1.6943$ & $0.8762$ & $0.8202$ & $1.6949$ & $0.8747$ \\
\textsf{wtd\_std\_atomic\_radius}
  & $0.4977$ & $0.2653$ & $0.7289$ & $0.4635$ & $0.2617$ & $0.7320$ & $0.4703$ & $0.2652$ & $0.7302$ & $0.4651$ \\
\textsf{wtd\_mean\_ElectronAffinity}
  & $-0.4427$ & $-0.5513$ & $-0.3334$ & $0.2180$ & $-0.5535$ & $-0.3314$ & $0.2221$ & $-0.5516$ & $-0.3337$ & $0.2179$ \\
\textsf{wtd\_gmean\_FusionHeat}
  & $0.3414$ & $0.1973$ & $0.4799$ & $0.2827$ & $0.1937$ & $0.4843$ & $0.2906$ & $0.1990$ & $0.4838$ & $0.2848$ \\
\textsf{wtd\_gmean\_ThermalConductivity}
  & $-0.4318$ & $-0.5805$ & $-0.2949$ & $0.2857$ & $-0.5852$ & $-0.2904$ & $0.2948$ & $-0.5717$ & $-0.2919$ & $0.2799$ \\
\textsf{wtd\_std\_ThermalConductivity}
  & $0.7197$ & $0.5776$ & $0.8614$ & $0.2838$ & $0.5753$ & $0.8638$ & $0.2885$ & $0.5772$ & $0.8623$ & $0.2851$ \\
\textsf{wtd\_entropy\_Valence}
  & $-0.9761$ & $-1.3618$ & $-0.5947$ & $0.7671$ & $-1.3671$ & $-0.5892$ & $0.7779$ & $-1.3643$ & $-0.5878$ & $0.7765$ \\
\textsf{wtd\_std\_Valence}
  & $-0.4924$ & $-0.6706$ & $-0.3136$ & $0.3569$ & $-0.6738$ & $-0.3107$ & $0.3631$ & $-0.6716$ & $-0.3131$ & $0.3585$ \\
\bottomrule
\end{tabular}%
}
\end{table*}

\begin{table*}[!htb]
\centering
\caption{Coefficient estimates, 95\% confidence interval endpoints,
and interval lengths at $\tau=0.5$, each averaged over 500 Poisson
subsamples.}
\label{tab:sc-poisson500-05}
\small
\setlength{\tabcolsep}{3pt}
\renewcommand{\arraystretch}{1.18}
\resizebox{\linewidth}{!}{%
\begin{tabular}{@{}l*{10}{r}@{}}
\toprule
 & & \multicolumn{3}{c}{EL} & \multicolumn{3}{c}{Boot} & \multicolumn{3}{c}{Wald} \\
\cmidrule(lr){3-5}\cmidrule(lr){6-8}\cmidrule(l){9-11}
Selected predictor & Estimate & Lower & Upper & Length & Lower & Upper & Length & Lower & Upper & Length \\
\midrule
\textsf{mean\_atomic\_mass}
  & $0.3842$ & $0.1937$ & $0.5725$ & $0.3788$ & $0.1909$ & $0.5758$ & $0.3848$ & $0.1954$ & $0.5731$ & $0.3777$ \\
\textsf{wtd\_mean\_atomic\_mass}
  & $-0.8737$ & $-1.2143$ & $-0.5446$ & $0.6696$ & $-1.2203$ & $-0.5391$ & $0.6812$ & $-1.2120$ & $-0.5354$ & $0.6766$ \\
\textsf{wtd\_gmean\_atomic\_mass}
  & $0.6180$ & $0.2973$ & $0.9485$ & $0.6512$ & $0.2922$ & $0.9543$ & $0.6621$ & $0.2885$ & $0.9475$ & $0.6591$ \\
\textsf{range\_fie}
  & $0.6473$ & $0.3834$ & $0.9219$ & $0.5385$ & $0.3785$ & $0.9275$ & $0.5490$ & $0.3760$ & $0.9186$ & $0.5426$ \\
\textsf{wtd\_std\_fie}
  & $-0.5750$ & $-0.9192$ & $-0.2381$ & $0.6810$ & $-0.9243$ & $-0.2331$ & $0.6912$ & $-0.9193$ & $-0.2308$ & $0.6884$ \\
\textsf{wtd\_mean\_atomic\_radius}
  & $1.9850$ & $1.3433$ & $2.6254$ & $1.2821$ & $1.3375$ & $2.6308$ & $1.2933$ & $1.3374$ & $2.6325$ & $1.2952$ \\
\textsf{gmean\_atomic\_radius}
  & $-0.2658$ & $-0.4078$ & $-0.1266$ & $0.2812$ & $-0.4097$ & $-0.1249$ & $0.2848$ & $-0.4060$ & $-0.1255$ & $0.2805$ \\
\textsf{wtd\_gmean\_atomic\_radius}
  & $-1.9008$ & $-2.6929$ & $-1.1113$ & $1.5816$ & $-2.6999$ & $-1.1048$ & $1.5951$ & $-2.6981$ & $-1.1035$ & $1.5946$ \\
\textsf{wtd\_entropy\_atomic\_radius}
  & $0.5137$ & $0.3476$ & $0.6759$ & $0.3283$ & $0.3458$ & $0.6777$ & $0.3319$ & $0.3496$ & $0.6778$ & $0.3283$ \\
\textsf{mean\_Density}
  & $-0.3173$ & $-0.4633$ & $-0.1714$ & $0.2918$ & $-0.4660$ & $-0.1685$ & $0.2975$ & $-0.4629$ & $-0.1716$ & $0.2913$ \\
\textsf{wtd\_mean\_ElectronAffinity}
  & $-0.2938$ & $-0.3863$ & $-0.2056$ & $0.1807$ & $-0.3883$ & $-0.2044$ & $0.1839$ & $-0.3844$ & $-0.2032$ & $0.1812$ \\
\textsf{wtd\_entropy\_ElectronAffinity}
  & $-0.3230$ & $-0.4465$ & $-0.1992$ & $0.2473$ & $-0.4482$ & $-0.1978$ & $0.2504$ & $-0.4466$ & $-0.1994$ & $0.2472$ \\
\textsf{wtd\_gmean\_FusionHeat}
  & $0.2591$ & $0.1451$ & $0.3688$ & $0.2237$ & $0.1426$ & $0.3729$ & $0.2303$ & $0.1467$ & $0.3715$ & $0.2248$ \\
\textsf{wtd\_range\_ThermalConductivity}
  & $-0.4225$ & $-0.5525$ & $-0.2877$ & $0.2648$ & $-0.5570$ & $-0.2829$ & $0.2741$ & $-0.5533$ & $-0.2917$ & $0.2616$ \\
\textsf{wtd\_std\_ThermalConductivity}
  & $0.9777$ & $0.8031$ & $1.1517$ & $0.3486$ & $0.7999$ & $1.1551$ & $0.3552$ & $0.8036$ & $1.1517$ & $0.3481$ \\
\bottomrule
\end{tabular}%
}
\end{table*}

\begin{table*}[!htb]
\centering
\caption{Coefficient estimates, 95\% confidence interval endpoints,
and interval lengths at $\tau=0.8$, each averaged over 500 Poisson
subsamples.}
\label{tab:superconductivity-intervals-tau08}
\small
\setlength{\tabcolsep}{3pt}
\renewcommand{\arraystretch}{1.18}
\resizebox{\linewidth}{!}{%
\begin{tabular}{@{}l*{10}{r}@{}}
\toprule
 & & \multicolumn{3}{c}{EL} & \multicolumn{3}{c}{Boot} & \multicolumn{3}{c}{Wald} \\
\cmidrule(lr){3-5}\cmidrule(lr){6-8}\cmidrule(l){9-11}
Selected predictor & Estimate & Lower & Upper & Length & Lower & Upper & Length & Lower & Upper & Length \\
\midrule
\textsf{mean\_atomic\_mass}
  & $0.3888$ & $0.2052$ & $0.5624$ & $0.3572$ & $0.2038$ & $0.5640$ & $0.3602$ & $0.2067$ & $0.5709$ & $0.3642$ \\
\textsf{wtd\_mean\_atomic\_mass}
  & $-0.7772$ & $-1.0712$ & $-0.4878$ & $0.5833$ & $-1.0736$ & $-0.4816$ & $0.5921$ & $-1.0779$ & $-0.4764$ & $0.6015$ \\
\textsf{wtd\_gmean\_atomic\_mass}
  & $0.4315$ & $0.1542$ & $0.7004$ & $0.5462$ & $0.1424$ & $0.7146$ & $0.5722$ & $0.1416$ & $0.7215$ & $0.5800$ \\
\textsf{mean\_fie}
  & $-3.5672$ & $-4.3474$ & $-2.7235$ & $1.6239$ & $-4.3662$ & $-2.7044$ & $1.6618$ & $-4.4344$ & $-2.7000$ & $1.7344$ \\
\textsf{wtd\_mean\_fie}
  & $7.1335$ & $5.5600$ & $8.6339$ & $3.0739$ & $5.5423$ & $8.6459$ & $3.1036$ & $5.5007$ & $8.7663$ & $3.2656$ \\
\textsf{gmean\_fie}
  & $3.1798$ & $2.3827$ & $3.8823$ & $1.4996$ & $2.3718$ & $3.8989$ & $1.5271$ & $2.3994$ & $3.9603$ & $1.5609$ \\
\textsf{wtd\_gmean\_fie}
  & $-5.7332$ & $-7.1655$ & $-4.4325$ & $2.7330$ & $-7.1807$ & $-4.4191$ & $2.7615$ & $-7.1386$ & $-4.3278$ & $2.8108$ \\
\textsf{range\_fie}
  & $1.1251$ & $0.8012$ & $1.4837$ & $0.6825$ & $0.7941$ & $1.4898$ & $0.6957$ & $0.7961$ & $1.4540$ & $0.6580$ \\
\textsf{wtd\_std\_fie}
  & $-1.4463$ & $-1.8367$ & $-0.9946$ & $0.8420$ & $-1.8421$ & $-0.9888$ & $0.8533$ & $-1.8763$ & $-1.0164$ & $0.8600$ \\
\textsf{mean\_atomic\_radius}
  & $0.9903$ & $0.5778$ & $1.3585$ & $0.7807$ & $0.5717$ & $1.3608$ & $0.7892$ & $0.5796$ & $1.4010$ & $0.8213$ \\
\textsf{wtd\_mean\_atomic\_radius}
  & $0.7985$ & $0.4681$ & $1.1198$ & $0.6517$ & $0.4633$ & $1.1326$ & $0.6693$ & $0.4807$ & $1.1164$ & $0.6357$ \\
\textsf{gmean\_atomic\_radius}
  & $-1.4419$ & $-1.8979$ & $-0.9503$ & $0.9476$ & $-1.9084$ & $-0.9420$ & $0.9664$ & $-1.9365$ & $-0.9473$ & $0.9892$ \\
\textsf{wtd\_entropy\_atomic\_radius}
  & $0.7455$ & $0.4193$ & $1.0882$ & $0.6689$ & $0.4156$ & $1.0934$ & $0.6778$ & $0.3902$ & $1.1008$ & $0.7106$ \\
\textsf{mean\_Density}
  & $-0.4213$ & $-0.5940$ & $-0.2446$ & $0.3494$ & $-0.5962$ & $-0.2295$ & $0.3667$ & $-0.5863$ & $-0.2564$ & $0.3298$ \\
\textsf{wtd\_gmean\_ElectronAffinity}
  & $-0.3311$ & $-0.4125$ & $-0.2590$ & $0.1535$ & $-0.4115$ & $-0.2598$ & $0.1517$ & $-0.4080$ & $-0.2542$ & $0.1538$ \\
\textsf{wtd\_gmean\_FusionHeat}
  & $0.3036$ & $0.2035$ & $0.4085$ & $0.2049$ & $0.2019$ & $0.4091$ & $0.2072$ & $0.2048$ & $0.4025$ & $0.1977$ \\
\textsf{wtd\_gmean\_ThermalConductivity}
  & $-0.2134$ & $-0.3479$ & $-0.0994$ & $0.2485$ & $-0.3558$ & $-0.0943$ & $0.2615$ & $-0.3512$ & $-0.0755$ & $0.2757$ \\
\textsf{wtd\_std\_ThermalConductivity}
  & $0.4817$ & $0.3809$ & $0.6023$ & $0.2214$ & $0.3803$ & $0.6024$ & $0.2221$ & $0.3567$ & $0.6066$ & $0.2499$ \\
\textsf{wtd\_entropy\_Valence}
  & $-0.6571$ & $-1.0000$ & $-0.3210$ & $0.6791$ & $-1.0041$ & $-0.3184$ & $0.6857$ & $-1.0006$ & $-0.3136$ & $0.6870$ \\
\bottomrule
\end{tabular}%
}
\end{table*}

\begin{table*}[!htb]
\centering
\caption{Coefficient estimates, 95\% confidence interval endpoints,
and interval lengths at $\tau=0.9$, each averaged over 500 Poisson
subsamples.}
\label{tab:sc-poisson500-09}
\small
\setlength{\tabcolsep}{3pt}
\renewcommand{\arraystretch}{1.18}
\resizebox{\linewidth}{!}{%
\begin{tabular}{@{}l*{10}{r}@{}}
\toprule
 & & \multicolumn{3}{c}{EL} & \multicolumn{3}{c}{Boot} & \multicolumn{3}{c}{Wald} \\
\cmidrule(lr){3-5}\cmidrule(lr){6-8}\cmidrule(l){9-11}
Selected predictor & Estimate & Lower & Upper & Length & Lower & Upper & Length & Lower & Upper & Length \\
\midrule
\textsf{wtd\_entropy\_atomic\_mass}
  & $0.6655$ & $0.4792$ & $0.8551$ & $0.3759$ & $0.4766$ & $0.8576$ & $0.3811$ & $0.4780$ & $0.8530$ & $0.3750$ \\
\textsf{mean\_fie}
  & $-2.1625$ & $-2.9571$ & $-1.3673$ & $1.5897$ & $-2.9681$ & $-1.3548$ & $1.6133$ & $-2.9669$ & $-1.3581$ & $1.6089$ \\
\textsf{wtd\_mean\_fie}
  & $5.2411$ & $3.5881$ & $6.8650$ & $3.2770$ & $3.5663$ & $6.8842$ & $3.3179$ & $3.5687$ & $6.9135$ & $3.3448$ \\
\textsf{gmean\_fie}
  & $1.8138$ & $1.0925$ & $2.5341$ & $1.4416$ & $1.0800$ & $2.5440$ & $1.4639$ & $1.0849$ & $2.5427$ & $1.4578$ \\
\textsf{wtd\_gmean\_fie}
  & $-4.0174$ & $-5.4218$ & $-2.5907$ & $2.8311$ & $-5.4383$ & $-2.5725$ & $2.8658$ & $-5.4615$ & $-2.5734$ & $2.8881$ \\
\textsf{range\_fie}
  & $0.8566$ & $0.5388$ & $1.1708$ & $0.6320$ & $0.5339$ & $1.1759$ & $0.6420$ & $0.5381$ & $1.1750$ & $0.6369$ \\
\textsf{wtd\_std\_fie}
  & $-1.0705$ & $-1.5107$ & $-0.6134$ & $0.8972$ & $-1.5169$ & $-0.6063$ & $0.9106$ & $-1.5247$ & $-0.6164$ & $0.9083$ \\
\textsf{wtd\_mean\_atomic\_radius}
  & $0.5354$ & $0.3208$ & $0.7373$ & $0.4165$ & $0.3171$ & $0.7427$ & $0.4256$ & $0.3293$ & $0.7416$ & $0.4122$ \\
\textsf{gmean\_atomic\_radius}
  & $-0.3310$ & $-0.4973$ & $-0.1658$ & $0.3315$ & $-0.5004$ & $-0.1630$ & $0.3373$ & $-0.4955$ & $-0.1665$ & $0.3289$ \\
\textsf{std\_atomic\_radius}
  & $0.1996$ & $0.0573$ & $0.3467$ & $0.2894$ & $0.0557$ & $0.3482$ & $0.2925$ & $0.0560$ & $0.3432$ & $0.2872$ \\
\textsf{mean\_Density}
  & $-0.1902$ & $-0.2890$ & $-0.0834$ & $0.2056$ & $-0.2900$ & $-0.0817$ & $0.2082$ & $-0.2913$ & $-0.0892$ & $0.2021$ \\
\textsf{wtd\_gmean\_ElectronAffinity}
  & $-0.3099$ & $-0.3891$ & $-0.2370$ & $0.1521$ & $-0.3892$ & $-0.2360$ & $0.1532$ & $-0.3846$ & $-0.2351$ & $0.1495$ \\
\textsf{wtd\_gmean\_FusionHeat}
  & $0.2350$ & $0.1429$ & $0.3291$ & $0.1862$ & $0.1410$ & $0.3308$ & $0.1898$ & $0.1430$ & $0.3270$ & $0.1839$ \\
\textsf{wtd\_mean\_ThermalConductivity}
  & $0.5069$ & $0.2417$ & $0.7758$ & $0.5341$ & $0.2381$ & $0.7810$ & $0.5429$ & $0.2413$ & $0.7724$ & $0.5311$ \\
\textsf{wtd\_gmean\_ThermalConductivity}
  & $-0.4520$ & $-0.6551$ & $-0.2514$ & $0.4037$ & $-0.6583$ & $-0.2490$ & $0.4094$ & $-0.6516$ & $-0.2523$ & $0.3994$ \\
\textsf{wtd\_range\_ThermalConductivity}
  & $-0.2999$ & $-0.4631$ & $-0.1325$ & $0.3306$ & $-0.4669$ & $-0.1297$ & $0.3372$ & $-0.4633$ & $-0.1366$ & $0.3267$ \\
\textsf{wtd\_std\_ThermalConductivity}
  & $0.3346$ & $0.1257$ & $0.5387$ & $0.4130$ & $0.1230$ & $0.5396$ & $0.4166$ & $0.1283$ & $0.5410$ & $0.4127$ \\
\textsf{wtd\_entropy\_Valence}
  & $-0.6068$ & $-0.8170$ & $-0.4008$ & $0.4162$ & $-0.8198$ & $-0.3978$ & $0.4220$ & $-0.8155$ & $-0.3982$ & $0.4173$ \\
\bottomrule
\end{tabular}%
}
\end{table*}

\subsection{Out-of-sample prediction}
\label{subsec:sc-prediction}

In Section~\ref{subsec:sc-inference}, we use all 21263 records
to select a predictor set at each expectile level. At a given
level, EL, Boot, and Wald construct confidence intervals for the
coefficients in the same selected model.
To evaluate prediction on new records, we repeat the training and
test split 500 times. In each split, we randomly draw 20000 records
without replacement for training, assign 400 to each of 50 workers,
and set aside the remaining $q=1263$ records for testing. Using only
the training records, we select
variables, and fit the selected model to compute the Poisson inclusion
probabilities. We then refit the model on a Poisson subsample with
expected size 500 using inverse probability weights. We apply the
training-set means and standard deviations to the corresponding test
predictors and use the refitted coefficients to predict the test
responses.
For each expectile level, we summarize the prediction errors on the
test sets across the 500 splits. We also count how many of the 500
training sets lead to the selection of each descriptor to assess
how consistently it is selected as the training data change.

Let $e_{i,\tau}=Y_i-\widehat Y_{i,\tau}$ denote the prediction error
on the log-temperature scale. We compute
$
\mathrm{MSPE}_{\tau}=\frac{1}{q}\sum_{i=1}^{q}e_{i,\tau}^{2},
\mathrm{MAE}_{\tau}=\frac{1}{q}\sum_{i=1}^{q}|e_{i,\tau}|,
$
and also report both metrics after scaling the errors by the
training-set standard deviation of $Y$. The test expectile loss is
$
\mathrm{ELoss}_{\tau}
=\frac{1}{q}\sum_{i=1}^{q}
\bigl\{\tau\,\mathbf{1}(e_{i,\tau}\geq0)
      +(1-\tau)\,\mathbf{1}(e_{i,\tau}<0)\bigr\}e_{i,\tau}^{2}.
$
Table~\ref{tab:superconductivity-prediction} summarizes model size and
out-of-sample prediction errors at $\tau=0.1,0.5,0.8,0.9$ across
500 training--test splits. On the $\log(T_c)$ scale, the conditional
mean model ($\tau=0.5$) has the lowest mean squared prediction error
(MSPE), at 0.844, compared with 0.988 at $\tau=0.8$ and 1.176 at
$\tau=0.9$. The mean absolute errors (MAEs) at $\tau=0.5$ and
$\tau=0.8$ are nearly identical (0.660 and 0.659), while the MAE
at $\tau=0.9$ is 0.717. The lower expectile model ($\tau=0.1$)
has the largest MSPE (1.661) and MAE (1.060). The $\tau=0.8$ model
selects 14.82 predictors on average, compared with 11.93 for the
conditional mean model and 16.00 for the $\tau=0.9$ model.
At $\tau=0.8$, the fitting loss assigns four times as much weight
to underprediction as to overprediction of the same magnitude.
On the $\log(T_c)$ scale, the $\tau=0.8$ and conditional mean fits
have nearly identical test MAEs (0.659 and 0.660), while the MSPE
is higher at $\tau=0.8$ (0.988 versus 0.844). For screening,
we compare how many records with measured $T_c\geq77$~K each
ranking retains at the same shortlist size.

Table~\ref{tab:superconductivity-selection} ranks descriptors by
the number of training splits in which they are selected. At
$\tau=0.8$, each of the ten highest-ranked descriptors is selected
in at least 496 of the 500 splits. Three descriptors rank in the
top ten at all four expectile levels:
\textsf{wtd\_gmean\_FusionHeat},
\textsf{wtd\_std\_ThermalConductivity}, and
\textsf{wtd\_mean\_atomic\_radius}. At $\tau=0.8$, they are selected
in 499, 499, and 498 splits, respectively, and all three have
positive slopes in the model fitted to the full data at this level.
The frequent selection of \textsf{wtd\_std\_ThermalConductivity}
and \textsf{wtd\_mean\_atomic\_radius} is consistent with earlier
work on predicting $T_c$ from chemical composition.
\citet{Hamidieh2018} found that descriptors derived from thermal
conductivity, atomic radius, valence, electron affinity, and
atomic mass contributed substantially to predictive accuracy.
In their tuned random forest model, \citet{GarciaNieto2024}
ranked \textsf{wtd\_std\_ThermalConductivity} first in variable
importance, followed by the ranges of elemental thermal
conductivity and atomic radius. In our $\tau=0.8$ model, the
positive slope of \textsf{wtd\_std\_ThermalConductivity} indicates
that greater variation in thermal conductivity among the
constituent elements, weighted by their atomic fractions, is
associated with a higher fitted expectile of $\log(T_c)$, holding
the other selected descriptors fixed.

Among the descriptors shared by the two upper expectile models,
\textsf{wtd\_mean\_fie} ranks in the top ten at both $\tau=0.8$
and $\tau=0.9$, with 497 and 500 selections, respectively.
At $\tau=0.1$, \textsf{wtd\_std\_atomic\_radius} and
\textsf{wtd\_std\_Valence} are selected in 451 and 411 splits,
respectively. The top-ten rankings also vary with how an
elemental property is summarized. For example,
\textsf{mean\_atomic\_mass} ranks in the top ten only at $\tau=0.8$,
whereas \textsf{wtd\_mean\_atomic\_mass} ranks in the top ten
at $\tau=0.5,0.8,0.9$. The frequent selection and positive
full-data slopes of \textsf{wtd\_gmean\_FusionHeat} and
\textsf{wtd\_std\_ThermalConductivity} motivate evaluating these
two descriptors in the 77~K screening analysis.

\begin{table*}[!htb]
\centering\small
\caption{Mean model size and test error across 500 training--test splits.
Sample standard deviations are shown in parentheses.}
\label{tab:superconductivity-prediction}
\begin{minipage}{\linewidth}
\centering
\begin{tabular*}{\linewidth}{@{}l@{\extracolsep{\fill}}rrrr@{}}
\toprule
Measure & $\tau=0.1$ & $\tau=0.5$ & $\tau=0.8$ & $\tau=0.9$ \\
\midrule
Number of selected predictors & 10.68 (1.95) & 11.93 (2.79) & 14.82 (3.46) & 16.00 (3.61) \\
\addlinespace
\multicolumn{5}{@{}l}{\itshape Standardized log-temperature scale} \\
MSPE & 0.668 (0.047) & 0.340 (0.031) & 0.397 (0.040) & 0.473 (0.044) \\
MAE  & 0.672 (0.025) & 0.419 (0.014) & 0.418 (0.016) & 0.455 (0.019) \\
\addlinespace
\multicolumn{5}{@{}l}{\itshape Log-temperature scale} \\
MSPE & 1.661 (0.116) & 0.844 (0.075) & 0.988 (0.096) & 1.176 (0.107) \\
MAE  & 1.060 (0.038) & 0.660 (0.022) & 0.659 (0.025) & 0.717 (0.029) \\
Expectile loss & 0.309 (0.043) & 0.422 (0.037) & 0.247 (0.019) & 0.148 (0.011) \\
\bottomrule
\end{tabular*}
\end{minipage}
\end{table*}

\begin{table*}[!htb]
\centering\small
\caption{Selection counts across 500 training--test splits for the ten
most frequently selected predictors at each expectile level. Boldface
indicates predictors in the top ten at all four levels. A dash indicates
that the predictor is outside the top ten at that level.}
\label{tab:superconductivity-selection}
\begin{tabular*}{\linewidth}{@{\extracolsep{\fill}}lrrrr@{}}
\toprule
Predictor & $\tau=0.1$ & $\tau=0.5$ & $\tau=0.8$ & $\tau=0.9$ \\
\midrule
\textbf{\textsf{wtd\_gmean\_FusionHeat}}          & 469 & 403 & 499 & 500 \\
\textbf{\textsf{wtd\_mean\_atomic\_radius}}       & 393 & 397 & 498 & 500 \\
\textbf{\textsf{wtd\_std\_ThermalConductivity}}   & 500 & 500 & 499 & 478 \\
\addlinespace
\textsf{gmean\_atomic\_radius}                    & --- & 313 & 498 & 495 \\
\textsf{mean\_atomic\_mass}                       & --- & --- & 498 & --- \\
\textsf{mean\_Density}                            & --- & 298 & --- & 473 \\
\textsf{range\_Valence}                           & 396 & --- & --- & --- \\
\textsf{wtd\_entropy\_atomic\_radius}             & 399 & 419 & 498 & --- \\
\textsf{wtd\_entropy\_ElectronAffinity}           & --- & 287 & --- & --- \\
\textsf{wtd\_entropy\_Valence}                    & 385 & --- & 498 & 492 \\
\textsf{wtd\_gmean\_ElectronAffinity}             & --- & --- & --- & 500 \\
\textsf{wtd\_gmean\_ThermalConductivity}          & 403 & --- & 496 & 457 \\
\textsf{wtd\_mean\_atomic\_mass}                  & --- & 238 & 499 & 442 \\
\textsf{wtd\_mean\_ElectronAffinity}              & 469 & 398 & --- & --- \\
\textsf{wtd\_mean\_fie}                           & --- & --- & 497 & 500 \\
\textsf{wtd\_range\_ThermalConductivity}          & --- & 311 & --- & --- \\
\textsf{wtd\_std\_atomic\_radius}                 & 451 & --- & --- & --- \\
\textsf{wtd\_std\_Valence}                        & 411 & --- & --- & --- \\
\bottomrule
\end{tabular*}
\end{table*}

\subsection{Prioritizing Cu--O records for screening at 77~K}
\label{subsec:sc-screening}

\begin{figure}[!htb]
\centering
\includegraphics[width=\linewidth]{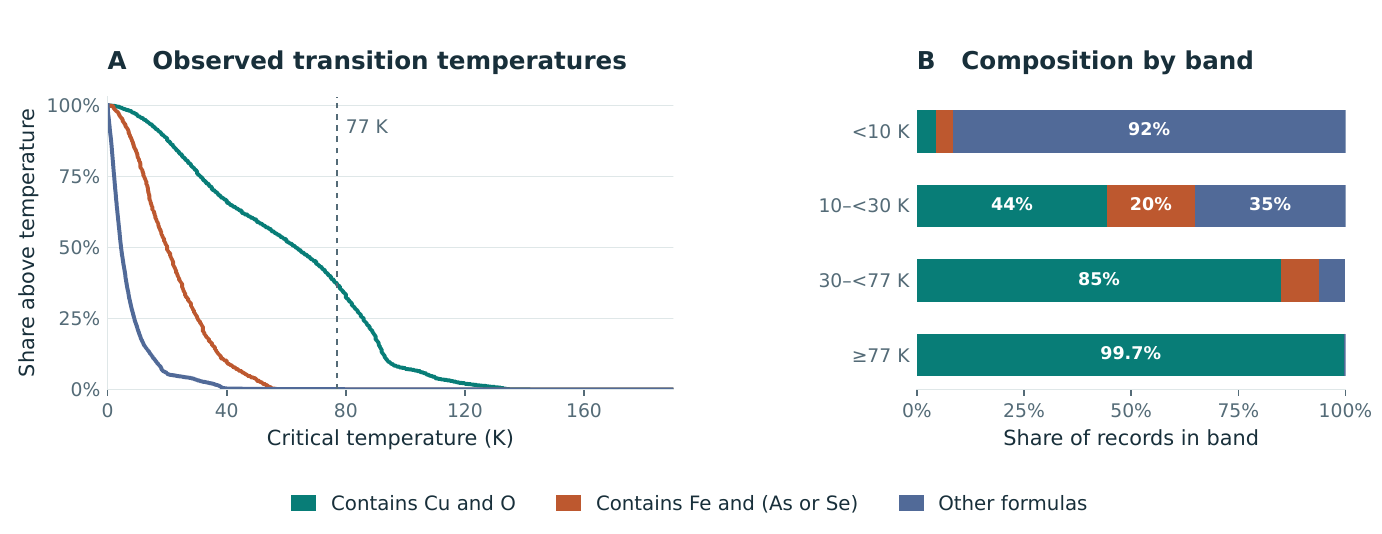}
\caption{Critical temperature by elemental composition.
(A) Fraction of records in each composition group reaching or
exceeding each temperature. The dashed line marks 77~K.
(B) Composition of each temperature band.}
\label{fig:sc-composition}
\end{figure}

Section~\ref{subsec:sc-prediction} evaluates how accurately the
models predict $\log(T_c)$ across the full temperature range.
Here we ask which materials should receive priority for follow-up
when only a limited number can be examined. Our goal is to use
elemental composition to identify as many records as possible with
measured $T_c\geq77$~K, a threshold close to the normal boiling
point of nitrogen. We focus on records containing both copper and
oxygen (Cu--O) because they account for 3941 of the 3952 records
that reach 77~K (Figure~\ref{fig:sc-composition}). Restricting the
search to this group retains 99.7\% of all qualifying records.
Within the group, however, only 3941 of 10532 records (37.42\%)
qualify. We therefore compare ways to prioritize these records
under the same follow-up budget.

As a baseline, we use two descriptors available before $T_c$ is
measured, \textsf{wtd\_gmean\_FusionHeat} and
\textsf{wtd\_std\_ThermalConductivity}. Both have positive estimated
slopes at all four expectile levels in the full-data analysis, and
each was selected in 499 of the 500 training splits at $\tau=0.8$.
We divide the Cu--O records into five folds by composition. For
each held-out fold, we set the cutoff for each descriptor at its
one-third quantile in the other four folds. Requiring both
descriptors to exceed their cutoffs selects 6243 records across
the five held-out folds. Requiring at least one to exceed its
cutoff selects 7806. These two rules determine the shortlist
sizes used for all subsequent comparisons.
We compare each rule with three rankings based on predicted
$\log(T_c)$. The conditional mean ranking ($\tau=0.5$) gives equal
weight to underprediction and overprediction during fitting. The
upper expectile rankings give underprediction four times as much
weight as overprediction at $\tau=0.8$ and nine times as much at
$\tau=0.9$, for errors of equal magnitude. Including $\tau=0.8$
allows us to examine whether a moderate penalty for underprediction
brings more qualifying records onto the shortlist and whether
increasing that penalty further improves screening.

For the model-based rankings, we use a separate five-fold split of
the 7510 distinct Cu--O compositions, keeping records with identical
atomic fractions in the same fold. For each held-out fold, we use
the other four folds to standardize the predictors and select
variables by distributed voting and HBIC across 50 workers. We fit
each selected model on a Poisson subsample of expected size 500.
The three models share the same folds, worker assignments, and
random numbers for subsampling. At each shortlist size, we allocate
places to the held-out folds in proportion to their numbers of
records. Within each fold, we fill those places in descending order
of the fitted values and then combine the five selections.

For a laboratory with a fixed number of places for follow-up, the
results in Table~\ref{tab:sc-cuo-ranking} favor giving priority to
Cu--O candidates with the highest predicted conditional mean of
$\log(T_c)$ ($\tau=0.5$). At both shortlist sizes, all three
model-based rankings identified more records with measured
$T_c\geq77$~K than the corresponding descriptor rule, and the
conditional mean ranking identified the most. With 6243 places,
it identified 3308 qualifying records, 347 more than requiring both
descriptors to exceed their cutoffs. With 7806 places, it identified
3819 qualifying records, 242 more than requiring at least one
descriptor to exceed its cutoff. Giving extra weight to
underprediction during fitting led to more missed candidates in
this dataset. With 6243 places, the rankings at $\tau=0.8$ and
$\tau=0.9$ missed 103 and 152 more qualifying records, respectively,
than the conditional mean ranking. With 7806 places, these gaps fell
to 23 and 29. The moderate penalty at $\tau=0.8$ thus recovered 49
more qualifying records than the stronger penalty at $\tau=0.9$
when places were more limited, but only six more on the larger
shortlist. For a laboratory considering whether to expand follow-up,
511 of the 1563 records added under the conditional mean ranking
met the target, or about one in three. This reduced the number of
qualifying records missed from 633 to 122. The larger shortlist
therefore provides a practical option when high retention is the
priority: it captured 96.90\% of all qualifying Cu--O records while
leaving 2726 of the 10532 records (25.88\%) out of follow-up.

\begin{table*}[!htb]
\centering\small
\caption{Comparison of Cu--O screening methods for $T_c\geq77$~K.}
\label{tab:sc-cuo-ranking}
\begin{tabular}{@{}rlrrr@{}}
\toprule
Shortlist size & Screening method & Hits & Yield (\%) & Retention (\%) \\
\midrule
10532 & All Cu--O records                   & 3941 & 37.42 & 100.00 \\
\addlinespace
6243  & Both descriptors above cutoff       & 2961 & 47.43 & 75.13 \\
6243  & Conditional mean ($\tau=0.5$)       & 3308 & 52.99 & 83.94 \\
6243  & Upper expectile ($\tau=0.8$)        & 3205 & 51.34 & 81.32 \\
6243  & Upper expectile ($\tau=0.9$)        & 3156 & 50.55 & 80.08 \\
\addlinespace
7806  & At least one descriptor above cutoff & 3577 & 45.82 & 90.76 \\
7806  & Conditional mean ($\tau=0.5$)        & 3819 & 48.92 & 96.90 \\
7806  & Upper expectile ($\tau=0.8$)         & 3796 & 48.63 & 96.32 \\
7806  & Upper expectile ($\tau=0.9$)         & 3790 & 48.55 & 96.17 \\
\bottomrule
\end{tabular}
\par\smallskip
\begin{minipage}{\linewidth}
\footnotesize
A hit is a shortlisted record with measured $T_c\geq77$~K.
Yield is $100\times\text{hits}/\text{shortlist size}$, and retention
is $100\times\text{hits}/3941$, where 3941 is the number of qualifying
Cu--O records. For each descriptor, ``above cutoff'' means strictly
above its one-third quantile in the training folds.
\end{minipage}
\end{table*}

\section{Conclusion}\label{sec:conclusion}

We developed a distributed method for selecting predictors and
constructing confidence intervals and regions in high-dimensional
expectile regression. The method uses selection frequencies across
workers to form candidate models, refits each model using data from
all workers, and selects the final model by HBIC. Under the stated
conditions, it recovers the true model size and active set with
probability tending to one.
We use the selected full-data fit to choose Poisson subsampling
probabilities that account for differences in worker sample sizes.
Among Poisson designs with the same expected subsample size and
the same lower bound on inclusion probabilities, the proposed
design minimizes the sum of the conditional variances of the
one-step coefficient estimates. We showed that the
inverse-probability-weighted expectile estimator is asymptotically
normal and that the full and profile empirical likelihood (EL)
statistics have chi-square limits. The projected EL procedure
requires only one fit to the observed subsample to evaluate
candidate parameter values. It uses the same bootstrap refits to
calibrate marginal intervals for prespecified active coefficients
and joint regions for prespecified contrasts. Both achieve their
nominal coverage asymptotically.

Two extensions merit further study. The first is to allow some
regression coefficients to vary across workers while retaining
common coefficients for the other predictors. The second is to
study variable selection jointly across expectile levels to identify
predictors shared across levels and those specific to the lower or
upper expectiles.

\section*{Acknowledgments}
This paper is supported by National Natural Science Foundation of China (Grant No. 12571290), Natural
Science Foundation of Chongqing Municipality (Grant No. CSTB2026NSCQ-GPX1234), the Fundamental Research Funds for the Central Universities(Grant No. SWU-KT25018).

  \bibliographystyle{apalike}
  \bibliography{ref}

@article{Garg2026,
  author  = {Garg, Naresh},
  title   = {Empirical likelihood confidence regions for ordered bivariate means},
  journal = {Statistical Papers},
  year    = {2026},
  volume  = {67},
  pages   = {130},
  doi     = {10.1007/s00362-026-01912-0}
}

@article{DiCiccioRomano1989,
  author  = {DiCiccio, Thomas J. and Romano, Joseph P.},
  title   = {On adjustments based on the signed root of the empirical likelihood ratio statistic},
  journal = {Biometrika},
  year    = {1989},
  volume  = {76},
  number  = {3},
  pages   = {447--456},
  doi     = {10.1093/biomet/76.3.447}
}

@article{Owen1988,
  author  = {Owen, Art B.},
  title   = {Empirical likelihood ratio confidence intervals for a single functional},
  journal = {Biometrika},
  year    = {1988},
  volume  = {75},
  number  = {2},
  pages   = {237--249},
  doi     = {10.1093/biomet/75.2.237}
}

@article{newey1987,
  author  = {Newey, Whitney K. and Powell, James L.},
  title   = {Asymmetric Least Squares Estimation and Testing},
  journal = {Econometrica},
  year    = {1987},
  volume  = {55},
  number  = {4},
  pages   = {819--847},
  doi     = {10.2307/1911031}
}

@article{JiaoJinLu2015,
  author  = {Jiao, Yuling and Jin, Bangti and Lu, Xiliang},
  title   = {A primal dual active set with continuation algorithm for the {$\ell^0$}-regularized optimization problem},
  journal = {Applied and Computational Harmonic Analysis},
  year    = {2015},
  volume  = {39},
  number  = {3},
  pages   = {400--426},
  doi     = {10.1016/j.acha.2014.10.001}
}

@article{HuangJiaoLiuLu2018,
  author  = {Huang, Jian and Jiao, Yuling and Liu, Yanyan and Lu, Xiliang},
  title   = {A Constructive Approach to {$L_0$} Penalized Regression},
  journal = {Journal of Machine Learning Research},
  year    = {2018},
  volume  = {19},
  number  = {10},
  pages   = {1--37},
  url     = {https://jmlr.org/papers/v19/17-194.html}
}

@article{MingYang2025SDAR,
  author  = {Ming, Hao and Yang, Hu},
  title   = {Bias-enhanced support detection and root finding approach},
  journal = {Statistics and Computing},
  year    = {2025},
  volume  = {35},
  pages   = {162},
  doi     = {10.1007/s11222-025-10702-x}
}

@article{WenEtAl2020BeSS,
  author  = {Wen, Canhong and Zhang, Aijun and Quan, Shijie and Wang, Xueqin},
  title   = {{BeSS}: An {R} Package for Best Subset Selection in Linear, Logistic and {Cox} Proportional Hazards Models},
  journal = {Journal of Statistical Software},
  year    = {2020},
  volume  = {94},
  number  = {4},
  pages   = {1--24},
  doi     = {10.18637/jss.v094.i04}
}

@article{ZhuEtAl2020ABESS,
  author  = {Zhu, Junxian and Wen, Canhong and Zhu, Jin and Zhang, Heping and Wang, Xueqin},
  title   = {A polynomial algorithm for best-subset selection problem},
  journal = {Proceedings of the National Academy of Sciences},
  year    = {2020},
  volume  = {117},
  number  = {52},
  pages   = {33117--33123},
  doi     = {10.1073/pnas.2014241117}
}

@article{MingYang2025Distributed,
  author  = {Ming, Hao and Yang, Hu},
  title   = {Distributed algorithm for best subset regression},
  journal = {Expert Systems with Applications},
  year    = {2025},
  volume  = {277},
  pages   = {127224},
  doi     = {10.1016/j.eswa.2025.127224}
}

@article{MingYangXia2025,
  author  = {Ming, Hao and Yang, Hu and Xia, Xiaochao},
  title   = {{$L_0$}-regularized high-dimensional sparse multiplicative models},
  journal = {Statistical Theory and Related Fields},
  year    = {2025},
  volume  = {9},
  number  = {1},
  pages   = {59--83},
  doi     = {10.1080/24754269.2025.2460148}
}

@article{YangZhuGeorge2021,
  author  = {Yang, Yuehan and Zhu, Ji and George, Edward I.},
  title   = {{MuSP}: A multistep screening procedure for sparse recovery},
  journal = {Stat},
  year    = {2021},
  volume  = {10},
  pages   = {e352},
  doi     = {10.1002/sta4.352}
}

@article{LiangYang2026,
  author  = {Liang, Weixiong and Yang, Yuehan},
  title   = {Iterative sequential screening strategies for sparse recovery with computational advantages},
  journal = {Journal of Multivariate Analysis},
  year    = {2026},
  volume  = {212},
  pages   = {105570},
  doi     = {10.1016/j.jmva.2025.105570}
}

@article{ChengHondaLiPeng2014,
  author  = {Cheng, Ming-Yen and Honda, Toshio and Li, Jialiang and Peng, Heng},
  title   = {Nonparametric independence screening and structure identification for ultra-high dimensional longitudinal data},
  journal = {The Annals of Statistics},
  year    = {2014},
  volume  = {42},
  number  = {5},
  pages   = {1819--1849},
  doi     = {10.1214/14-AOS1236}
}

@article{LiZhengPengHuang2016,
  author  = {Li, Jialiang and Zheng, Qi and Peng, Limin and Huang, Zhipeng},
  title   = {Survival impact index and ultrahigh-dimensional model-free screening with survival outcomes},
  journal = {Biometrics},
  year    = {2016},
  volume  = {72},
  number  = {4},
  pages   = {1145--1154},
  doi     = {10.1111/biom.12499}
}

@article{YueLi2017,
  author  = {Yue, Mu and Li, Jialiang},
  title   = {Improvement screening for ultra-high dimensional data with censored survival outcomes and varying coefficients},
  journal = {The International Journal of Biostatistics},
  year    = {2017},
  volume  = {13},
  number  = {1},
  pages   = {20170024},
  doi     = {10.1515/ijb-2017-0024}
}

@article{YangYang2021AMM,
  author  = {Yang, Yuehan and Yang, Hu},
  title   = {Adaptive and reversed penalty for analysis of high-dimensional correlated data},
  journal = {Applied Mathematical Modelling},
  year    = {2021},
  volume  = {92},
  pages   = {63--77},
  doi     = {10.1016/j.apm.2020.11.004}
}

@article{XiaYangYang2022,
  author  = {Xia, Siwei and Yang, Yuehan and Yang, Hu},
  title   = {Sparse {Laplacian} shrinkage with the graphical lasso estimator for regression problems},
  journal = {TEST},
  year    = {2022},
  volume  = {31},
  number  = {1},
  pages   = {255--277},
  doi     = {10.1007/s11749-021-00779-7}
}

@article{TanYang2024Group,
  author  = {Tan, Zuoxun and Yang, Hu},
  title   = {Group sparse structural smoothing recovery: model, statistical properties and algorithm},
  journal = {Statistics and Computing},
  year    = {2024},
  volume  = {34},
  number  = {4},
  pages   = {122},
  doi     = {10.1007/s11222-024-10438-0}
}

@article{YangYang2018,
  author  = {Yang, Yuehan and Yang, Hu},
  title   = {Model selection consistency of lasso for empirical data},
  journal = {Chinese Annals of Mathematics, Series B},
  year    = {2018},
  volume  = {39},
  number  = {4},
  pages   = {607--620},
  doi     = {10.1007/s11401-018-0084-6}
}

@article{YangYang2021CSTM,
  author  = {Yang, Yuehan and Yang, Hu},
  title   = {Rates of convergence of the adaptive elastic net and the post-selection procedure in ultra-high dimensional sparse models},
  journal = {Communications in Statistics - Theory and Methods},
  year    = {2021},
  volume  = {50},
  number  = {1},
  pages   = {73--94},
  doi     = {10.1080/03610926.2019.1628991}
}

@article{LiXiaZhang2024Expectile,
  author  = {Li, Xiaoyan and Xia, Xiaochao and Zhang, Zhimin},
  title   = {{Poisson} subsampling-based estimation for growing-dimensional expectile regression in massive data},
  journal = {Statistics and Computing},
  year    = {2024},
  volume  = {34},
  pages   = {133},
  doi     = {10.1007/s11222-024-10449-x}
}

@article{YuEtAl2022,
  author  = {Yu, Jun and Wang, HaiYing and Ai, Mingyao and Zhang, Huiming},
  title   = {Optimal distributed subsampling for maximum quasi-likelihood estimators with massive data},
  journal = {Journal of the American Statistical Association},
  year    = {2022},
  volume  = {117},
  number  = {537},
  pages   = {265--276},
  doi     = {10.1080/01621459.2020.1773832}
}

@article{LiZhang2025,
  author  = {Li, Xiaoyan and Zhang, Zhimin},
  title   = {Efficient distributed estimation for expectile regression in increasing dimensions},
  journal = {Applied Mathematical Modelling},
  year    = {2025},
  volume  = {142},
  pages   = {115974},
  doi     = {10.1016/j.apm.2025.115974}
}

@article{LiXiaZhang2024Multiplicative,
  author  = {Li, Xiaoyan and Xia, Xiaochao and Zhang, Zhimin},
  title   = {Distributed subsampling for multiplicative regression},
  journal = {Statistics and Computing},
  year    = {2024},
  volume  = {34},
  pages   = {161},
  doi     = {10.1007/s11222-024-10477-7}
}

@article{QinLawless1994,
  author  = {Qin, Jin and Lawless, Jerry},
  title   = {Empirical likelihood and general estimating equations},
  journal = {The Annals of Statistics},
  year    = {1994},
  volume  = {22},
  number  = {1},
  pages   = {300--325},
  doi     = {10.1214/aos/1176325370}
}

@article{FuHuLi2024,
  author  = {Fu, Liya and Hu, Shuwen and Li, Jiaqi},
  title   = {Robust penalized empirical likelihood in high dimensional longitudinal data analysis},
  journal = {Journal of Statistical Planning and Inference},
  year    = {2024},
  volume  = {228},
  pages   = {11--22},
  doi     = {10.1016/j.jspi.2023.06.002}
}

@article{JaegerLazar2020,
  author  = {Jaeger, Adam and Lazar, Nicole A.},
  title   = {Split sample empirical likelihood},
  journal = {Computational Statistics~\textup{\&} Data Analysis},
  year    = {2020},
  volume  = {150},
  pages   = {106994},
  doi     = {10.1016/j.csda.2020.106994}
}

@article{MaWangZhou2022,
  author  = {Ma, Xuejun and Wang, Shaochen and Zhou, Wang},
  title   = {Statistical inference in massive datasets by empirical likelihood},
  journal = {Computational Statistics},
  year    = {2022},
  volume  = {37},
  pages   = {1143--1164},
  doi     = {10.1007/s00180-021-01153-9}
}

@article{ChenLiuYang2026,
  author  = {Chen, Xia and Liu, Yang and Yang, Weimin},
  title   = {A novel approach of empirical likelihood with massive data},
  journal = {Science China Mathematics},
  year    = {2026},
  volume  = {69},
  number  = {8},
  pages   = {2161--2180},
  doi     = {10.1007/s11425-023-2437-5}
}

@misc{WangXiong2025,
  author = {Wang, Yongda and Xiong, Shifeng},
  title  = {Nonparametric inference with massive data via grouped empirical likelihood},
  year   = {2025},
  note   = {{arXiv} preprint 2512.08182v1, December 9, 2025},
  url    = {https://arxiv.org/abs/2512.08182v1},
  doi    = {10.48550/arXiv.2512.08182}
}

@article{FanEtAl2026ELW,
  author  = {Fan, Yan and Liu, Yang and Liu, Yukun and Qin, Jing},
  title   = {Nearly optimal two-step {Poisson} sampling and empirical likelihood weighting estimation for {M}-estimation with big data},
  journal = {Statistica Sinica},
  year    = {2026},
  volume  = {36},
  number  = {3},
  pages   = {1113--1132},
  doi     = {10.5705/ss.202023.0274}
}

@article{HjortMcKeagueVanKeilegom2009,
  author  = {Hjort, Nils Lid and McKeague, Ian W. and Van Keilegom, Ingrid},
  title   = {Extending the Scope of Empirical Likelihood},
  journal = {The Annals of Statistics},
  year    = {2009},
  volume  = {37},
  number  = {3},
  pages   = {1079--1111},
  doi     = {10.1214/07-AOS555}
}

@article{Wainwright2009,
  author  = {Wainwright, Martin J.},
  title   = {Sharp thresholds for high-dimensional and noisy sparsity recovery using {$\ell_1$}-constrained quadratic programming ({Lasso})},
  journal = {IEEE Transactions on Information Theory},
  year    = {2009},
  volume  = {55},
  pages   = {2183--2202},
  doi     = {10.1109/TIT.2009.2016018}
}

@article{ZhangHuang2008,
  author  = {Zhang, Cun-Hui and Huang, Jian},
  title   = {The sparsity and bias of the {Lasso} selection in high-dimensional linear regression},
  journal = {The Annals of Statistics},
  year    = {2008},
  volume  = {36},
  pages   = {1567--1594},
  doi     = {10.1214/07-AOS520}
}

@article{Hamidieh2018,
  author  = {Hamidieh, Kam},
  title   = {A data-driven statistical model for predicting the critical temperature of a superconductor},
  journal = {Computational Materials Science},
  year    = {2018},
  volume  = {154},
  pages   = {346--354},
  doi     = {10.1016/j.commatsci.2018.07.052}
}

@misc{HamidiehUCI2018,
  author       = {Hamidieh, Kam},
  title        = {{Superconductivty Data}},
  year         = {2018},
  howpublished = {{UCI} Machine Learning Repository},
  note         = {Dataset. \url{https://archive.ics.uci.edu/dataset/464/superconductivty+data}},
  doi          = {10.24432/C53P47},
  url          = {https://archive.ics.uci.edu/dataset/464/superconductivty+data}
}

@article{GarciaNieto2024,
  author  = {Garc{\'i}a Nieto, Paulino Jos{\'e} and Garc{\'i}a Gonzalo, Esperanza and Men{\'e}ndez Garc{\'i}a, Luis Alfonso and {\'A}lvarez-de Prado, Laura and Bernardo S{\'a}nchez, Antonio},
  title   = {Predicting the critical superconducting temperature using the random forest, {MLP} neural network, {M5} model tree and multivariate linear regression},
  journal = {Alexandria Engineering Journal},
  year    = {2024},
  volume  = {86},
  pages   = {144--156},
  doi     = {10.1016/j.aej.2023.11.034}
}

\end{document}